\documentclass[12pt,a4paper]{article}
\usepackage[a4paper,margin=2.5cm]{geometry}
\usepackage[T1]{fontenc}
\usepackage{lmodern,microtype,amsmath,amssymb,amsthm,booktabs,enumitem}
\usepackage{tikz,needspace,setspace}
\usepackage[font=small,labelfont=bf,labelsep=period,justification=raggedright]{caption}
\usetikzlibrary{shapes.geometric}
\usepackage[round,authoryear]{natbib}
\usepackage[unicode,bookmarksnumbered,hidelinks]{hyperref}
\usepackage{bookmark}
\hypersetup{pdftitle={Equal budgets across tiers},pdfauthor={Siwei Chen and Pengbo Wang},pdfkeywords={Random assignment, equal incomes, stochastic dominance, school choice}}
\newtheorem{theorem}{Theorem}
\newtheorem{proposition}{Proposition}
\newtheorem{lemma}{Lemma}
\newtheorem{corollary}{Corollary}
\theoremstyle{definition}
\newtheorem{definition}{Definition}
\newcommand{\one}{\mathbf 1}
\newcommand{\R}{\mathbb R}
\newcommand{\SD}{\mathrm{SD}}
\allowdisplaybreaks[1]

\renewenvironment{abstract}
  {\begin{center}\normalsize\bfseries\abstractname\end{center}
   \begin{list}{}{\leftmargin=.35em\rightmargin=.35em\setlength{\topsep}{0pt}}
   \item[]\ignorespaces}
  {\end{list}}
\title{Equal budgets across tiers}
\author{Siwei Chen\thanks{\raggedright Corresponding author. Lingnan College, Sun Yat-sen University, Guangzhou, China. Email:~\href{mailto:chensw6@mail.sysu.edu.cn}{chensw6@mail.sysu.edu.cn}. ORCID:~\href{https://orcid.org/0000-0002-8486-2251}{0000-0002-8486-2251}.}
\and Pengbo Wang\thanks{\raggedright Lingnan College, Sun Yat-sen University, Guangzhou, China. Email:~\href{mailto:illusory0101@gmail.com}{illusory0101@gmail.com}.}}
\date{}
\begin{document}
\raggedbottom
\begin{titlepage}
\thispagestyle{plain}
\maketitle
\begin{abstract}
\normalsize
A school district assigns lotteries to families who agree on the order of school tiers but may rank schools differently within them. At every cutoff in its ranking, each family should have at least as good a chance of getting one of its top choices under its own lottery as it would under any other family's lottery. We ask when families would choose such lotteries at common prices and equal budgets for some utilities consistent with their rankings. When all seats fill, counts of complete rankings reported together in each pair of tiers determine exactly which seat designs meet both requirements. Families who rank a tier alike receive the same lottery there, so differences in what families spend in one tier must cancel across tiers. If the district guarantees only equal chances of entering each tier, identical pairwise counts can give opposite answers. With at most two schools per tier, the pattern of demand for scarce seats also determines the minimum number of seats the district must move to restore equal budgets. In one district, exchanging two families' fallback rankings forces the district to move a quarter of all seats, however large the district grows.
\end{abstract}
\begin{list}{}{\leftmargin=.35em\rightmargin=.35em
  \setlength{\topsep}{0pt}\setlength{\itemsep}{0pt}\setlength{\parsep}{0pt}}
\item[] \textbf{Keywords}\quad Random assignment, equal incomes, stochastic dominance, school choice

\item[] \textbf{JEL classification}\quad C78, D47, D63
\end{list}
\end{titlepage}
\setcounter{page}{2}

\section{Introduction}
A family may welcome its chance at a popular school yet prefer another family's lottery because it offers a better fallback. Suppose a district promises every family that, at each cutoff in its ranking, its chance of getting one of its top choices is at least as high as under any other family's lottery. Could the district also give families equal budgets and let each choose its assigned lottery at common school prices? The answer depends both on the seats at each school and on who wants the popular schools and the fallbacks.

Consider eight families and four schools. All families prefer either of the popular schools, $A$ and $B$, to either fallback, $C$ or $D$. There is one seat each at $A$ and $D$ and three each at $B$ and $C$. Four families favor $A$ among the popular schools and $C$ among the fallbacks. The other four favor $B$ and $D$. Give every family a half chance in each tier. The first group shares the single $A$ seat, takes the rest of its upper-tier probability at $B$, and gets $C$ whenever it falls back. The second group always gets $B$ in the upper tier and shares the single $D$ seat, taking the rest of its fallback probability at $C$.

At prices of three for $A$, two for $B$, zero for $C$, and one for $D$, a family in the first group spends $5/4$ in the upper tier and nothing below. A family in the second spends one above and $1/4$ below. Both can choose their lotteries with the same budget for suitable utilities consistent with their rankings.

Now exchange the fallback rankings of one family from each group. Every school has the same seats and the same number of first choices within its tier as before. All families still compare the same set of popular schools, so fairness gives each a half chance in the upper tier. An $AC$ family and a $BC$ family also agree on which three schools they rank above $D$. Fairness gives them the same total probability at those three schools. Subtracting their common upper-tier probability leaves the same chance at $C$, and hence at $D$. Their fallback bills must coincide.

Yet the $AC$ family must spend more in the upper tier. The four families who favor $A$ have two upper-tier seats between them and only one at $A$, so some must take $B$. If $A$ cost no more than $B$, they could switch to $A$ without increasing their expenditure. Hence $A$ must cost more. A family that favors $B$ buys only $B$ in the upper tier, whereas fairness divides the $A$ seat equally among its four fans. After the exchange, the $AC$ family's extra spending has no offset in the fallback tier.

Theorem~\ref{thm:general} identifies what the district needs to know to detect such a failure. With all seats filled, the counts of complete local rankings reported together in each pair of tiers determine which seat designs admit a fair allocation at equal budgets. The result allows any number of tiers and any number of schools per tier. To see why pairs suffice, consider families who rank the schools in one tier alike. Fairness at successive cutoffs gives them the same lottery in that tier, so they pay the same bill there. A family's total bill is the sum of the bills for its local rankings. These totals coincide precisely when their variance is zero, and computing that variance uses only one tier or a pair at a time. If the district guarantees only equal chances of entering each tier, families with the same local ranking may receive different local lotteries. Identical pairwise counts can then give opposite answers for the very same seats.

With at most two schools per tier, seat counts reveal which families must pay a premium. A school is scarce when its share of seats in the tier falls short of the share of families who rank it first there. Compare two mixtures of families with the same proportions of first choices in every balanced tier. If one mixture has at least as large a share of scarce-school fans in every imbalanced tier and strictly more in one, its members pay more on average whatever the prices. Theorem~\ref{thm:affine} shows that every failure of equal budgets admits such a comparison. The same comparisons determine the minimum number of seats the district must move within tiers to restore support (Theorem~\ref{thm:repair}). In the opening example, replicate the population and seats in proportion and then exchange just two families' fallback rankings. The cheapest repair moves a quarter of all seats, however large the district grows.

The district can also ask whether a different lottery would let it keep the seats in place. In binary tiers, the only candidate is probabilistic serial (PS), under which families simultaneously take probability at their favorite available schools at the same rate. With three schools in a tier, the district can sometimes adjust a second-choice probability. For three specified pairs of rankings we identify exactly when the group that spends less on fallbacks can use its saving to buy a larger chance at its second-choice popular school, restoring equal budgets when PS fails. Section~\ref{sec:mechanisms} also considers random priority (RP), which lets families choose in a random queue.

All these results ask whether \emph{some} utilities consistent with the rankings allow families to choose a fair assignment. A district that has elicited families' utilities must support the assignment at those particular values. Fairness gives two families with the same ranking identical lotteries. If both buy shares in three schools, they can still value the middle school differently enough to benefit from trade, even at unequal incomes. When every ranking is repeated and utilities vary independently across families, support is possible only on a set of measure zero, except in two-tier markets where each school's seat share in its tier equals its share of local first choices (Theorem~\ref{thm:cardinal}).

Even families of the same type who share a utility function face a further restriction from equal budgets. In the eight-family district their measured trade-offs must satisfy an exact equality across the two groups. With twelve families and room to adjust a second-choice probability, equal budgets can hold for an open set of type utilities, although each fixed compatible lottery still imposes an equality.

\subsection{Related literature}
\citet{HZ} give agents equal token budgets with which to buy lotteries over indivisible positions. We ask which populations and seat counts allow such a market to satisfy every family's rank-cutoff comparisons. Our ordinal test allows any utilities consistent with the reports. When utilities are measured, we can also identify what equating incomes adds to the restrictions imposed by common prices alone. \citet{HLY} evaluate a given assignment using prices that may be personalized, \citet{HMPY} allow prices to depend on school priorities, and \citet{MP} decentralize efficient allocations with individual budgets.

\citet{LZ} study when welfare properties select PS on a domain with a common tier order. On their binary-tier domain we characterize the populations and capacities for which families can buy a fair lottery at equal incomes. \citet{BM} establish that PS is ordinally efficient and envy-free in the sense of stochastic dominance. \citet{BH} and \citet{HHKKU} characterize PS by additional axioms, and \citet{Cho} identifies economies in which its assignment is uniquely efficient and envy-free in that sense. Related work studies random priority on tiered domains and its coincidence with PS \citep{CJQS,CJZ}. Our finite-market result on support at equal incomes complements the interpretation of random priority via random endowments and its convergence to PS under replication \citep{AS,CK}.

The comparison of mixtures in binary tiers is related to cancellation conditions for additive representations \citep{Scott}. Here the seats determine the signs of the bill differences, so moving seats can eliminate an obstruction. Our cardinal results also relate to ordinal fairness and incentives \citep{Basteck,BE23}. \citet{Zhou} studies the conflict between symmetry, Pareto optimality and strategy-proofness for assignment rules. \citet[p.~579]{BE25} illustrate how equal treatment by ranking can conflict with ex ante efficiency when utilities differ. At a fixed population with repeated rankings, we identify the seat designs for which a fair equal-budget allocation exists for every consistent utility profile.

Sections~\ref{sec:model} and~\ref{sec:general} derive the price conditions and show why pairwise counts suffice. Sections~\ref{sec:binary} and~\ref{sec:repair} use seat counts to locate shortages and determine how many seats a repair requires. Section~\ref{sec:mechanisms} compares PS and RP and gives a seat test for three-school tiers. Sections~\ref{sec:fair} and~\ref{sec:cardinal} examine the roles of rank-cutoff fairness, full enrollment, and information about utility intensities.

\section{Model and prices}\label{sec:model}

There are $N$ families and a set $O$ of $m$ schools. School $o$ has positive integer capacity $q_o$, with $\sum_o q_o\ge N$. Family $i$ reports a strict ranking $\succ_i$ over schools. Its lottery $x_i$ is a probability vector on $O$, and $x_i(U)=\sum_{o\in U}x_{io}$ is its probability of attending a school in $U$. The assignment matrix $X=(x_{io})$ has one row $x_i$ per family and one column per school. It is feasible if $\sum_i x_{io}\le q_o$ at each school. A school with unused capacity has slack supply.

A school price is the cost of one unit of attendance probability. All families face the same prices $p\in\R_+^m$ and budget $b\ge0$. Given a utility vector $u_i$ that strictly represents $\succ_i$, family $i$ chooses a lottery by solving
\[
        \max_{y\ge0}\ u_i\cdot y \qquad\text{subject to }\quad \one\cdot y=1,\quad p\cdot y\le b .
\]

\Needspace{5\baselineskip}
\begin{definition}
An assignment has \emph{equal-income support} if, at a common price vector and budget, each family's assigned lottery solves its demand problem and every school with slack supply has price zero. In the ordinal model, support means that some profile of strictly representing expected utilities meets this condition. Families with identical ranks may have different intensities. A family may be indifferent among affordable lotteries.
\end{definition}

We use stochastic dominance (SD) to compare lotteries at the reported ranking. Write $v\succeq_i^{\SD}w$ if $v$ assigns at least as much probability as $w$ to each initial segment of family $i$'s ranking. Strict SD dominance adds a strict inequality at some segment.
\begin{definition}
An assignment is \emph{SD-envy-free} if $x_i\succeq_i^{\SD}x_j$ for every ordered pair of families. An assignment is \emph{compatible} if it is SD-envy-free and has equal-income support.
\end{definition}

An assignment is \emph{ordinally efficient} if no feasible assignment weakly SD-improves every row and strictly improves at least one.

Call row $i$ \emph{binding} when it differs from the sure lottery on family $i$'s first choice. The revealed-price graph $G_X$ has schools as vertices. It has an arc $s\to o$ whenever a family with a binding row receives positive probability at $s$ and prefers $o$ to $s$. At supporting prices that family must pay more to move probability from $s$ to $o$.

\begin{lemma}\label{lem:reduction}
Equal-income support exists precisely when there are nonnegative prices and a nonnegative budget with $p_o>p_s$ on every arc, $p\cdot x_i=b$ on binding rows, $p\cdot x_i\le b$ on sure first choices, and $p_o=0$ at schools with slack supply.
\end{lemma}
\begin{proof}
The finite demand linear program has a free row-sum multiplier $\alpha_i$ and a budget multiplier $\mu_i\ge0$. Its dual inequalities are $u_{io}\le\alpha_i+\mu_i p_o$ with equality on the support of $x_i$. If $\mu_i=0$, every school purchased maximizes $u_i$, hence is the unique first choice. A binding row therefore spends the budget. For $x_{is}>0$ and $o\succ_i s$, the dual inequalities imply $p_o>p_s$.

Conversely, for each school $s$ purchased by a family with a binding row, set $u_{is}=p_s$. The arc inequalities order these utilities strictly by preference. For a block of unconsumed schools between two consumed ones, the lower endpoint's price is strictly below the price of the higher endpoint and of every school in the block. There is therefore room just above the lower endpoint to choose utilities in the required order, each no larger than its school's price. The same construction works above the highest-ranked school purchased. Below the lowest-ranked one, each successive utility can be chosen below both the school's price and the preceding utility. Every affordable lottery $y$ now satisfies $u_i\cdot y\le p\cdot y\le b=u_i\cdot x_i$. A family assigned its first choice with certainty maximizes any representing utility as long as it can afford that lottery.
\end{proof}

\section{Tier expenditures and pairwise information}\label{sec:general}

Partition the schools into $L\ge2$ nonempty tiers. Every family prefers every school in tier $\ell$ to every school in tier $\ell+1$ but can rank schools within a tier in any order. In Sections~\ref{sec:general}--\ref{sec:mechanisms} total capacity equals $N$ and all seats fill. Write $Q_\ell$ for the seats in tier $\ell$ and $\alpha_\ell=Q_\ell/N$ for their share. Let $\mathcal R_\ell$ be the set of complete rankings reported in tier $\ell$ and $n_{\ell r}$ the number of families reporting $r$ there. The observed household types are the tuples $t=(t_1,\ldots,t_L)$ in $\mathcal T$.

At every common tier boundary each family compares the same set of schools against every peer. Fairness therefore gives families the same probability $\alpha_\ell$ of entering tier $\ell$. If two families also rank the schools in that tier alike, the remaining cutoff comparisons give them the same probability at each school there. Write $z_r$ for this vector of unconditional probabilities. The lottery associated with a local report can change when the population or capacities change.

Write $\mathcal E_\ell$ for the set of attainable expenditure vectors in tier $\ell$, with one entry $e_r$ for each local ranking $r\in\mathcal R_\ell$. Suppressing the tier index, a bill vector belongs to this set if some real prices $p$ and nonnegative rows $z_r$ satisfy
\begin{align}
 \one\cdot z_r=\alpha_\ell,\quad &\sum_r n_{\ell r}z_{ro}=q_o, \label{eq:localcap}\\
 z_r(U)\ge z_s(U)&\quad\text{for each initial segment $U$ of $r$ and every $s$},\label{eq:localeq}\\
 z_{ro}>0,\ u\succ_r o&\quad\Longrightarrow\quad p_u>p_o,\label{eq:localorder}\\
 e_r&=p\cdot z_r. \label{eq:bill}
\end{align}
Tier prices may be translated, since every family has the same probability mass there. The district chooses the local lotteries as well as the prices. Appendix~\ref{app:local} shows how to obtain the attainable bills without fixing the lotteries in advance.

A family can spend more in one tier if it saves enough elsewhere. To test whether these differences cancel, draw a family uniformly from the population. Let $\xi$ contain one indicator for each observed local ranking, with $\xi_{\ell r}=1$ if the family reports $r$ in tier $\ell$. Write $\Sigma=\operatorname{Cov}(\xi)$. The counts in a single tier determine its diagonal block of $\Sigma$. Each off-diagonal block uses the cell counts for one pair of tiers.

\begin{theorem}\label{thm:general}
\bookmark[level=2,dest=theorem.\thetheorem]{Theorem \thetheorem. Pairwise ranking counts and equal budgets}
For any number and size of fully allocated tiers, a collection of local lotteries and prices satisfying \eqref{eq:localcap}--\eqref{eq:bill} can be assembled into a compatible assignment, allowing a common price translation in each tier, exactly when its expenditure vector $e=(e^1,\ldots,e^L)$, with $e^\ell\in\mathcal E_\ell$, satisfies
\[
                 \Sigma e=0
       \quad\Longleftrightarrow\quad
       \sum_{\ell=1}^L e^\ell_{t_\ell}
       \text{ is constant over all observed household types }t .
\]
Every compatible assignment arises in this way. Populations with identical pairwise tables of complete local rankings therefore admit the same capacity designs and, for each design, the same local lotteries and prices. Under pairwise independence, a design is compatible exactly when every tier can attain constant local bills.
\end{theorem}
\begin{proof}
Every family ranks the first $\ell$ tiers above all the remaining schools. Mutual SD-envy-freeness therefore equalizes the probability each family receives in those first $\ell$ tiers. Market clearing fixes that probability at $(Q_1+\cdots+Q_\ell)/N$, so taking differences across successive tier boundaries gives each family mass $\alpha_\ell$ in tier $\ell$. Within that tier, earlier tiers contribute the same mass to every cutoff comparison. Two families with the same local ranking must then receive identical probabilities at every school in the tier. What remains of fairness and market clearing is exactly \eqref{eq:localeq} and \eqref{eq:localcap}. Since each family receives positive mass below the first tier, its budget binds and Lemma~\ref{lem:reduction} gives the local price comparisons in \eqref{eq:localorder}.

At these local prices, the household drawn from the population spends $\xi^\top e$. All observed households spend the same amount exactly when $\operatorname{Var}(\xi^\top e)=e^\top\Sigma e=0$, or equivalently $\Sigma e=0$ because $\Sigma$ is positive semidefinite. Expanding the variance gives one term for each tier and a covariance term for each pair. The pairwise counts thus determine the variance, and their margins determine the local feasible sets. Under pairwise independence, the covariance terms vanish, so total expenditures coincide precisely when expenditures are constant within every tier.

Conversely, concatenate the local rows on the observed reports. They clear all seats and satisfy every SD comparison. Starting with the lowest tier, translate its prices to be nonnegative, then raise each higher tier's prices above all prices below. Each translation changes everyone's bill by the same amount. The prices now satisfy all revealed comparisons, and Lemma~\ref{lem:reduction} makes each row optimal at the common total bill.
\end{proof}

\subsection{Counts and missing pairwise tables}

For a design that fills every seat, the district can check equal budgets in two ways. With linked household records, the district can keep the marginal counts in each tier and check expenditure once for each distinct household type. With pairwise records, it can instead check $\Sigma e=0$ using the number of families in each cell. Knowing only which cells are occupied can leave the answer open. In the four-tier example in Section~\ref{sec:binary}, every cell of every pairwise table is occupied, yet the cell counts matter for equal budgets.

Any given pairwise table can be decisive. Give every tier two schools, labeled 1 and 0, and set aside two tiers. In each of these two tiers half the families prefer school 1. Give school 1 a quarter of the first tier's seats and three quarters of the second's. In one population every family that prefers school 1 in the first tier also prefers it in the second. In another, the two preferences are independent. In the remaining tiers the two schools split the seats equally and the two rankings occur with equal frequency, independently across those tiers and independently of the designated pair.

All tables except the one for that pair agree across the two populations. As in the opening district, the first population can offset its two scarcity premiums. In the second, pairwise independence requires equal expenditures within each tier, which a strict premium rules out. Taking $N=8L\,2^{L-2}$ families and $N/L$ seats per tier makes both populations and all capacities integral.

A district with incomplete records can still ask whether \emph{every} joint distribution consistent with its tables permits equal budgets, or whether \emph{some} joint distribution does. Allow divisible populations, and let $\Pi$ be the nonempty polytope of joint type frequencies with the given one-tier margins and available pair counts. All distributions in $\Pi$ have the same local feasible sets. For any attainable local expenditure vector $e$, they also have the same mean expenditure, so its variance $e^\top\Sigma(\pi)e$ is affine in the joint frequencies $\pi$ and nonnegative throughout $\Pi$.

To test whether every distribution works, it suffices to test one distribution in the relative interior of $\Pi$. If some $e$ has zero variance there, its nonnegative affine variance must vanish throughout $\Pi$, so the same $e$ works everywhere. To test whether any distribution works, it suffices to check the vertices. If the variance vanishes at a convex combination of vertices, it vanishes at each vertex with positive weight in that combination. For integer populations these tests apply at replica sizes that realize all vertices and a point in the relative interior. When the data are rational, a common multiple of the denominators of the vertices and their average realizes all these distributions, as does any further replication.

\subsection{Two-tier pairings and separate tier balance}

With two tiers $H,F$, represent each local ranking by a vertex and each observed pair by an edge joining the corresponding vertices. On an edge $(r,s)$ the common budget gives $e_r+f_s=b$. Along any path, two steps lead to a vertex on the same side with the same expenditure. Thus the connected components describe all bill equalities that follow from the pairing alone.

Choose component 0 as a reference. Write $\mathcal B_T$ for the vectors of component bill differences attainable in tier $T$ under \eqref{eq:localcap}--\eqref{eq:bill}, requiring equal bills on the same side of each component. Theorem~\ref{thm:general} becomes
\[
                     \mathcal B_H\cap(-\mathcal B_F)\ne\varnothing .
\]
With two components, both tiers must attain zero differences or differences of strictly opposite signs, since prices can be scaled separately in each tier. With more components, the same prices in a tier must deliver all the offsets at once. Appendix~\ref{app:local} gives an example in which three bills appear in opposite orders across the tiers but the gaps between them preclude equal budgets.

\begin{figure}[!htbp]
\centering
\begin{tikzpicture}[x=1cm,y=1cm,
type/.style={draw,rectangle,fill=black!8,inner xsep=3pt,inner ysep=2pt,font=\small},
report/.style={draw,ellipse,inner xsep=3pt,inner ysep=1.7pt,font=\small},
panel/.style={font=\small}]
\begin{scope}
\node[panel] at (0,2.20) {Two tiers after the exchange};
\node[report] (a) at (0,1.2) {$A$};
\node[report] (b) at (0,-1.2) {$B$};
\node[report] (c) at (-1.6,0) {$C$};
\node[report] (d) at (1.6,0) {$D$};
\node[type] (ac) at (-.9,.68) {$AC$};
\node[type] (ad) at (.9,.68) {$AD$};
\node[type] (bc) at (-.9,-.68) {$BC$};
\node[type] (bd) at (.9,-.68) {$BD$};
\draw (a)--(ac)--(c)--(bc)--(b)--(bd)--(d)--(ad)--(a);
\end{scope}
\begin{scope}[xshift=6.2cm]
\node[panel] at (0,2.20) {Three tiers};
\node[type] (t0) at (0,.55) {$000$};
\node[type] (t1) at (-1.62,-.94) {$011$};
\node[type] (t2) at (1.62,-.94) {$101$};
\node[report] (p0) at (0,1.43) {$(3,0)$};
\node[report] (p1) at (-1.07,-.13) {$(1,0)$};
\node[report] (p2) at (1.07,-.13) {$(2,0)$};
\node[report] (p3) at (0,-.94) {$(3,1)$};
\node[report] (p4) at (-2.38,-1.60) {$(2,1)$};
\node[report] (p5) at (2.38,-1.60) {$(1,1)$};
\draw (p0)--(t0)--(p1)--(t1)--(p3)--(t2)--(p2)--(t0) (t1)--(p4) (t2)--(p5);
\end{scope}
\end{tikzpicture}
\caption{Links between household types (boxes) and local reports (ovals). On the left, $AC$ and $BC$ have the same fallback bill, so equal budgets require them to spend the same amount in the upper tier. On the right, $(\ell,r)$ denotes report $r$ in tier $\ell$. Types $000$ and $011$ agree in tier 1, leaving two tier bills to offset each other.}\label{fig:links}
\end{figure}
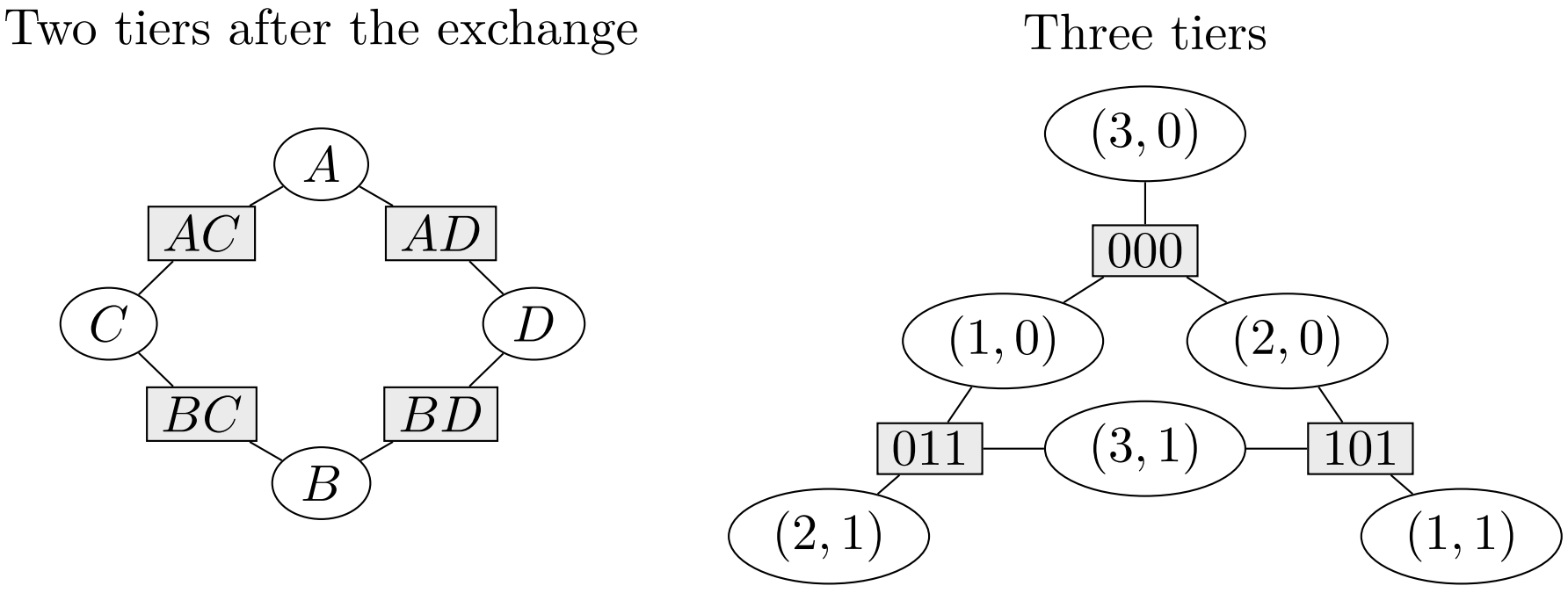

At fixed marginal counts, rearranging reports within the same component partition preserves compatibility. Merging components imposes additional bill equalities and can only rule out designs. Figure~\ref{fig:links} shows why this argument works in two tiers and where it breaks down in three. Section~\ref{sec:binary} calculates the bills in the three-tier example.

Write $n_o^{\rm fav}$ for the number of families who rank school $o$ first within its tier. If the reports force expenditures to be the same within each tier, these counts give a direct test of the seat design.

\begin{corollary}\label{cor:connected}
Suppose the pairing restrictions force all bills on each side to coincide, as under pairwise independence or in a connected two-tier graph. If every school is ranked first within its tier by at least one family, compatibility holds exactly when $q_o=\alpha_\ell n_o^{\rm fav}$ for every school in every tier. The compatible assignment is unique and gives each family its entire tier probability at its local favorite.
\end{corollary}
\begin{proof}
In each tier, a family whose favorite school has the lowest price can buy only that school by \eqref{eq:localorder}. Its expenditure is $\alpha_\ell$ times the minimum price. Since everyone spends that amount and receives the same tier mass, no family can buy a school priced above the minimum. Every school has positive capacity and clears, so prices must coincide within the tier. By \eqref{eq:localorder}, each family can then buy only its favorite. Conversely, the stated capacities clear under these lotteries, which satisfy all local SD comparisons. Prices constant within each tier and strictly descending from one tier to the next support them.
\end{proof}

If the district has only the two marginal lists of complete rankings, it can still ask whether some pairing of those lists permits equal budgets. There exists at least one compatible integer pairing if and only if some $e\in\mathcal E_H$, $f\in\mathcal E_F$ and $b$ give the same two multisets. Repeat each $e_r$ once per upper report of type $r$, and each $b-f_s$ once per lower report of type $s$. Necessity follows from common bills; for sufficiency match individual copies with equal multiset values and apply Theorem~\ref{thm:general}.

With $h$ distinct upper and $f'$ distinct lower reports, suppose $N\ge h+f'-1$. Every integer pairing is compatible exactly when both tiers can attain constant bills. To establish necessity, construct a connected pairing. Choose positive vertex degrees on each side bounded by the type counts and summing to $h+f'-1$. These are the degrees of a bipartite tree (remove a leaf and reduce an opposite degree exceeding one, inductively). Put one family on each tree edge and match the remaining reports freely. Connectedness gives necessity, and constant local bills work for every pairing. Below the population bound a connected integer pairing is impossible by edge counting.

\section{Seat shortages and the distribution of tier bills}\label{sec:binary}

When each tier has at most two schools, a shortage determines which families pay a premium. A single-school tier contributes the same bill to every family. In a two-school tier with unanimous preferences, local envy-freeness assigns every family the same capacity-determined row, and a strict price ladder supports the local ranking. These tiers contribute the same amount to every family's total.

Let $J$ index the remaining tiers, in which both rankings occur. In tier $j\in J$, label the schools 1 and 0, with $q_{j1}$ seats at school 1. A family reports $t_j=1$ if it prefers school 1 and $t_j=0$ if it prefers school 0. Write $\mathcal T$ for the resulting set of observed binary profiles and define
\[
 \begin{gathered}
 \theta_j=\Pr(t_j=1),\qquad \kappa_j=q_{j1}/Q_j,\\
 I=\{j\in J:\theta_j\ne\kappa_j\},\qquad s_j=\mathrm{sign}(\theta_j-\kappa_j)\ (j\in I).
 \end{gathered}
\]
Here the probability is the observed fraction of families. At an imbalanced tier, the \emph{scarce} school is the one whose seat share falls short of its fan share. Let $\mathcal L$ be the span of the differences $t-t^0$ between observed profiles and any fixed reference profile $t^0\in\mathcal T$. A mixture of profiles is a probability distribution on $\mathcal T$; its composition records, in each tier, the share favoring the designated school under those weights.

Write $\delta_j$ for the bill paid by fans of the designated school minus the bill paid by other families in tier $j$. The bill-difference vector lies in $\mathcal L^\perp$ exactly when all observed families pay the same total.

\Needspace{4\baselineskip}
\begin{theorem}\label{thm:affine}
\bookmark[level=2,dest=theorem.\thetheorem]{Theorem \thetheorem. The scarcity test in binary tiers}
The following conditions are equivalent.
\begin{enumerate}[label=(\roman*),nosep]
\item There is an SD-envy-free assignment with equal-income support.
\item There is a vector $\delta\in \mathcal L^\perp$ with $s_j\delta_j>0$ at every $j\in I$. Coordinates at balanced tiers are unrestricted.
\item There are no two mixtures of observed profiles that agree on every balanced tier's fan proportion while one has a weakly larger proportion favoring the scarce school in every imbalanced tier, strictly larger somewhere.
\end{enumerate}
Whenever these conditions hold the compatible assignment is unique and equals PS. If $\mathcal L=\R^J$, a compatible assignment exists exactly when all tiers in $J$ are balanced.
\end{theorem}
\begin{proof}
In a tier with both rankings, let $u$ and $v$ be the probabilities of school 1 for families that prefer it and for families that prefer school 0, respectively. Positive consumption of inferior schools by both groups would reveal both $p_1>p_0$ and $p_0>p_1$. At least one group therefore consumes only its favorite. Clearing determines the unique possible rows:
\[
 (u,v)=
 \begin{cases}
 (\alpha\kappa/\theta,0), & \theta>\kappa,\\
 (\alpha,0), & \theta=\kappa,\\
 (\alpha,\alpha(\kappa-\theta)/(1-\theta)), & \theta<\kappa .
 \end{cases}
\]
Each satisfies $u>v$ and local SD-envy-freeness. PS has exactly these rows: all families eat their favorite available school at unit speed and cross each tier boundary together after $\alpha$ units in that tier. The fan premium $\delta_j=(u-v)(p_1-p_0)$ can take every value of sign $s_j$ in an imbalanced tier and every real value at balance. Total expenditure differs across families only through $t\cdot\delta$. Theorem~\ref{thm:general} yields (i)--(ii), including uniqueness.

To see why mixtures identify every obstruction, put $B=J\setminus I$. An obstruction in (iii) gives $v\in \mathcal L$, $v_B=0$, with $s_jv_j\ge0$ for all $j\in I$ and a strict inequality somewhere. It has positive dot product with any sign-compatible $\delta$. Conversely every such $v$ is, up to positive scale, a difference between two compositions: express $v$ as a signed combination of profiles with coefficients summing to zero, and normalize its positive and negative parts.

In the absence of an obstruction the subspace $\{(s_jv_j)_{j\in I}:v\in \mathcal L,\ v_B=0\}$ misses the unit simplex. Strict separation from that compact simplex yields a strictly positive weight vector annihilating the subspace. Multiplying its coordinates by $s_j$ gives $\delta_I$. On $\mathcal L$, the functional $-\delta_I\cdot v_I$ depends only on $v_B$; extend that linear functional from the projected subspace to all balanced coordinates to get $\delta_B$. This proves (ii). If $I$ is empty take $\delta=0$.
\end{proof}

The four-tier example announced in Section~\ref{sec:general} illustrates why pairwise counts matter. Each tier has two schools and twelve seats. One population has eight households of each of the six types satisfying $t_1+t_2=t_3+t_4$. A second has three households of each of the sixteen possible types. Both populations therefore have 48 households, with 24 preferring school 1 in every tier, and every pair of reports is represented in every pair of tiers. Suppose school 1 has $(5,5,7,7)$ seats across the four tiers. The fan-proportional count is six in every tier, so the first two bill differences must be positive and the last two negative. In the first population, $\delta=(1,1,-1,-1)$ has exactly those signs and $t\cdot\delta=0$ for every observed type. In the second, types differing in one coordinate occur in every direction, forcing $\delta=0$. Thus only the first population can finance these seats at equal incomes.

In two binary tiers, three distinct tuples already span the plane. With exactly two complementary tuples, let $\theta$ be the share of one group and $\kappa_H,\kappa_F$ the seat shares of its preferred schools. A common budget exists exactly when
\[
                    \min(\kappa_H,\kappa_F)\le\theta\le\max(\kappa_H,\kappa_F).
\]
Indeed, the two premiums must cancel, and a balanced tier can supply a premium of either sign. This condition includes the endpoints, even when the other tier is imbalanced.

With a third tier, cancellation can arise even when shared reports connect all observed types. The right panel of Figure~\ref{fig:links} contains four families of each type $000$, $011$, and $101$. In order $(0,1)$, capacities are $(3,1),(3,1),(1,3)$. The first two designated schools have one third of the fans and one quarter of their tier's seats. The third has two thirds of the fans and three quarters of the seats. Each pair of household types agrees somewhere, so the incidence graph connecting families to their local rankings is connected. Nevertheless, $\delta=(1,1,-1)$ makes $t\cdot\delta=0$ for every observed type and has the required signs. PS can therefore be financed from equal incomes despite an imbalance in every tier. With three or more tiers, cancellation on this domain is governed by the affine span of the observed reports.

Some obstructions to equal budgets emerge only when mixtures of families are compared. Suppose the four observed profiles are $00011$, $00101$, $01010$, and $11100$, with ten families of each type. Give each tier eight seats, with the designated schools receiving $1,3,3,3,3$ seats, respectively. The designated school is scarce in every tier. No individual profile has at least as many scarce choices in every coordinate as another. Yet an equal mixture of the first and fourth types exceeds the corresponding mixture of the second and third at the first tier and agrees at all other tiers. This comparison alone rules out support.

Increasing the designated school's capacity from one to two seats in the first tier matches its share of fans. The vector $(0,1,1,1,1)$ then gives equal bills. No adjustment to the other tiers can eliminate this comparison while the first tier remains imbalanced in the same direction and the other tier totals stay fixed.

\subsection{Opposite rankings and endpoint capacities}\label{sec:opposite}
The price test extends to tiers of arbitrary size when two groups rank a common list in opposite directions. For example, families at opposite ends of a route can rank schools from west to east and from east to west, respectively. Interior schools can have positive capacity even though no family ranks them first. Across tiers, families' orientations can be paired arbitrarily.

\begin{proposition}\label{prop:opposite}
In each varying tier $j$, let $\delta_j$ denote the first group's bill minus the second group's. Let the two rankings be $1,\ldots,m_j$ and $m_j,\ldots,1$, with $\theta_j$ the fraction reporting the former. Define
\[
   I_+=\{j:q_{jm_j}>(1-\theta_j)Q_j\},\qquad
   I_-=\{j:q_{j1}>\theta_jQ_j\},\qquad
   B=J\setminus(I_+\cup I_-).
\]
An equal-income SD-envy-free assignment exists precisely when a vector $\delta\in \mathcal L^\perp$ satisfies $\delta_j>0$ on $I_+$ and $\delta_j<0$ on $I_-$, with unrestricted coordinates on $B$. Whenever it exists it is unique and equals PS. Unanimous tiers of any size add common bills. In particular only the two endpoint capacities and the tier total affect the financial test, although the interior capacities affect the lotteries.
\end{proposition}
\begin{proof}
Lay out school capacities on $[0,Q_j]$ in the first ranking's order. Let the first group take the first $\theta_j Q_j$ seats in this interval and the second group the rest, fractionally at a cut inside a school. These aggregate shares uniquely specify rows because equal local rankings get equal lotteries. Indeed, if a first-group family takes a school to the right of one taken by a second-group family, the revealed prices must go strictly in both directions. Hence this unique cut is necessary. It satisfies local SD because each group's allocated positions precede the other's in its own order. PS has the same tier masses and local equal treatment, and its ordinal efficiency rules out a crossing by an improving exchange. Thus PS gives exactly these rows.

If the cut is strictly inside endpoint $1$, the first group consumes only school $1$, while the second group consumes it with positive probability as well as schools it prefers. Prices strictly increasing from $1$ to $m_j$ satisfy its choices and its bill is strictly higher. This occurs exactly when $q_{j1}>\theta_j Q_j$. A cut inside endpoint $m_j$ gives the opposite sign. Scaling attains any premium of the required sign.

At a cut between schools, prices can decrease towards the cut on the first group's side and increase away from it on the other. Each side's prices can be translated independently, giving any bill difference. At a cut strictly inside an interior school, give the shared school price zero and use strict price steps rising outwards in both directions. Raising either endpoint price independently raises the bill of only its own group, so every real difference is attainable. These cases exhaust the cuts, including equality at an endpoint's inner boundary. Theorem~\ref{thm:general} now requires just $\delta\in \mathcal L^\perp$. When all families report the same order, equal treatment and market clearing determine their common lottery, which strictly ordered prices support.
\end{proof}

The mixture comparison in Theorem~\ref{thm:affine}(iii) still applies, with signed orientations $I_+,I_-$ and free tiers $B$. In a tier in $I_+$, the first group pays the premium because the second group cannot fill all seats at its favorite endpoint. With three or more schools, the district can eliminate this forced premium by moving seats from that endpoint to an interior school. For an endpoint with $q$ seats and fan-proportional target $q^\star<q$, the smallest number of transfers that makes its premium unrestricted is $q-\lfloor q^\star\rfloor$ if $\lfloor q^\star\rfloor\ge1$; otherwise, no such repair exists. The endpoint inequality gives necessity. For sufficiency, transfer exactly that many seats to an interior school while leaving the other endpoint fixed. Thus the classification identifies where seats can be moved without requiring an exact integer proportional split between the endpoints.

With three schools and at most two rankings, every pair of orders---including nonreversed pairs---also admits a direct seat test. Appendix~\ref{app:three} classifies the resulting bill signs. Two groups that disagree only over the placement of one school can sometimes attain either sign even when that school has too few seats for its fans.

\section{Capacity redesign and income dispersion}\label{sec:repair}

Suppose the district may move seats between the two schools in a tier while preserving the tier's total capacity and positive integer capacities at both schools. Moving one seat costs one. Preferences remain fixed, and tiers outside $J$ need no adjustment. Write $q_j=q_{j1}$ and $q_j^\star=Q_j\theta_j$ for the current and fan-proportional counts at the designated school. For any real $d$, define
\[
 c_j(d)=\min\{|x-q_j|:x\in\{1,\ldots,Q_j-1\},\
                       x=q_j^\star\ \text{or}\ (q_j^\star-x)d>0\},
\]
with empty minimum $+\infty$. Thus $c_j(d)$ is the cost of making premium $d$ possible in tier $j$. The district can balance the tier or move just enough seats to produce the required sign. To restore equal budgets, it must choose premiums that cancel across observed households---that is, a vector in $\mathcal L^\perp$. If $d=0$ and the proportional count is not an integer, the tier cannot supply that premium.

\begin{theorem}\label{thm:repair}
\bookmark[level=2,dest=theorem.\thetheorem]{Theorem \thetheorem. Minimum seat transfers}
The minimum number of transfers restoring compatibility is
\[
                 \mathsf M(q,\mathcal T)=\min_{\delta\in \mathcal L^\perp}\ \sum_{j\in J}c_j(\delta_j).
\]
If all $q_j^\star$ are integers, there is a solution that balances selected tiers and leaves all others unchanged. For each comparison witnessing failure in Theorem~\ref{thm:affine}(iii), mark the tiers where its scarce-school fan proportions differ strictly. Let $\mathcal C$ be the resulting collection of nonempty marked sets. Then
\[
            \mathsf M(q,\mathcal T)=
            \min_{S\subseteq I:\, S\cap C\ne\varnothing\ \forall C\in\mathcal C}
                   \sum_{j\in S}|q_j-q_j^\star| .
\]
\end{theorem}
\begin{proof}
Fix a proposed vector of premiums. In each tier, a capacity either balances the tier and leaves its premium unrestricted or generates the required strict sign. The capacities can be chosen independently across tiers, so Theorem~\ref{thm:affine} proves the first assertion in both directions. There are only finitely many coordinate sign patterns and seat vectors.

Now suppose $q_j^\star$ is integral. Holding the premium fixed, retain the original capacity whenever it is feasible. Otherwise, any adjustment that generates the required sign must reach or cross $q_j^\star$, and stopping there already works. Since $0<\theta_j<1$, this integral target lies strictly between the endpoints $0$ and $Q_j$.

Finally, balancing a set $S$ preserves the directions elsewhere. A comparison witnessing failure then survives exactly when it agrees on every tier in $S$, equivalently when its marked set misses $S$. This proves the second formula, including $S=\varnothing$.
\end{proof}

Theorem~\ref{thm:repair} measures the physical cost of preserving equal incomes; Corollary~\ref{cor:range} instead measures the income dispersion required when capacities remain fixed. At fixed capacities, existence is a linear-feasibility question: normalize $s_j\delta_j>0$ to $s_j\delta_j\ge1$. By contrast, redesign can encode arbitrary systems of interdependent scarcity comparisons. In particular, it can encode a directed graph in which each edge requires one node's premium to exceed another's. A unit-cost seat move at an edge removes that comparison, so compatibility requires breaking every directed cycle. Appendix~\ref{app:cycles} implements the reduction with the same total capacity in every tier and only one-seat deficits. Thus, checking a proposed repair is easy, whereas finding a minimum repair is computationally hard when the number of tiers is part of the input.

To measure the income differences needed to support PS at fixed capacities, give each family enough income to buy its PS lottery at common prices. Measure price differences in units such that every revealed strict price step is at least one. For a varying imbalanced tier, let $g_j=u_j-v_j>0$ be the designated-school probability difference in Theorem~\ref{thm:affine}. Write $a_j(\mu)$ for the share of mixture $\mu$ that favors the scarce school. Let $\mathcal M$ contain the ordered pairs of mixtures that agree on balanced tiers and satisfy $a_j(\mu)\ge a_j(\nu)$ on every imbalanced tier, with equality allowed everywhere.
\begin{corollary}\label{cor:range}
The least possible difference between the highest and lowest supporting incomes for PS is
\[
       \max_{(\mu,\nu)\in\mathcal M}\ \sum_{j\in I}g_j
                           [a_j(\mu)-a_j(\nu)] .
\]
\end{corollary}
\begin{proof}
All rows bind. On an imbalanced tier, admissible bill premiums satisfy $s_j\delta_j\ge g_j$, whereas a balanced tier's premium is free. Starting from the lowest tier, choose every new minimum price at least one above the preceding maximum. Raising tier $\ell$ by $c_\ell$ adds the common bill $\alpha_\ell c_\ell$. These translations enforce all cross-tier unit gaps, so minimizing the overall range is equivalent to minimizing $w$ subject to $w\ge(t-t')\cdot\delta$ for all observed pairs. Write $s_j\delta_j=g_j+y_j$, with $y_j\ge0$.

The linear-program dual assigns nonnegative weights summing to one to the pair constraints. Let $v$ be the weighted mean of $t-t'$. Free balanced premiums require $v_B=0$, and nonnegative $y_j$ require $s_jv_j\ge0$. Its objective is $\sum_{j\in I}g_js_jv_j$. The two marginals of the pair weights are exactly the mixtures in the statement; conversely, any such marginals can be coupled, for example independently. The primal is feasible and bounded below by zero, so equality is attained.
\end{proof}

\subsection{The cost of two changed reports}
Start from a compatible profile in the binary domain, with both rankings present and tier $j$ imbalanced. Replicate the population and capacities $k\ge2$ times. Exchange the reports at $j$ of one family of each orientation, leaving all other reports unchanged. The original profiles remain. Each new profile differs from an original profile in one coordinate, so the new difference space is exactly $\mathcal L+\mathrm{span}\{\mathbf e_j\}$, where $\mathbf e_j$ is the $j$th coordinate vector. Any supporting vector must therefore satisfy $\delta_j=0$, making the new profile incompatible. Two changed reports are the smallest nontrivial change that preserves marginal counts.

Any finite seat repair must move at least $k|q_j-q_j^\star|$ seats, and no repair is possible at that tier total unless $kq_j^\star$ is integral. This lower bound can be strict because making one premium zero can force others to vanish. If all varying tiers are balanced, favorite-only choices in those tiers and the common rows in unanimous tiers support every rearrangement with those margins.

The eight-family district makes the joint repair concrete. In school order $A,B,C,D$, its four possible PS lotteries and their bills are
\[
\begin{array}{c|cccc|c}
 &A&B&C&D&\text{bill at }(3,2,0,1)\\ \hline
 AC&1/4&1/4&1/2&0&5/4\\
 AD&1/4&1/4&1/4&1/4&3/2\\
 BC&0&1/2&1/2&0&1\\
 BD&0&1/2&1/4&1/4&5/4 .
\end{array}
\]
Initially, only $AC,BD$ occur. Exchanging one fallback report in each group leaves counts $(4k-1,1,1,4k-1)$. The four profiles now span the plane, so both tiers must balance. In the $8k$ market, this requires moving $k$ seats from $B$ to $A$ and $k$ from $C$ to $D$. The joint repair attains the bound of $2k$.

The same report exchange also has a distributional cost when capacities and PS lotteries remain fixed but household incomes may differ. Normalize every revealed strict price step to at least one, so the income range is measured per unit of price separation. For complementary groups with $\kappa_H<\theta<\kappa_F$ in the notation of Section~\ref{sec:binary}, suppose both original types remain after exchanging two fallback reports. The minimum range rises from zero to
\[
                 \frac{\alpha_H\kappa_H}{\theta}
                  +\frac{\alpha_F(1-\kappa_F)}{1-\theta}.
\]
All four pairings are then observed. One household pays both scarcity premiums and another pays neither. When the two within-tier price gaps are one, the difference between their bills is the sum of the two probability differences $u-v$ in the proof of Theorem~\ref{thm:affine}. Raising the entire upper tier enforces all cross-tier unit gaps without changing the range. The displayed matrix yields $1/2$ at every replica size. In the strict interior case, both scarce schools have at least one seat and their fan groups each have at least two families, because their shares of tier capacity exceed those seats. Thus, even the unreplicated two-group case retains both original types after the exchange.

The range captures only the two extremes. With the same unit-price normalization, let $\sigma$ denote the minimum population standard deviation of the incomes needed to buy the PS lotteries. For the vector $t$ of varying binary reports,
\[
       \sigma^2=\min_{\delta:\,s_j\delta_j\ge g_j,\ j\in I}
                          \delta^\top\operatorname{Cov}(t)\delta .
\]
Each family's bill differs from $t^\top\delta$ by a common constant, and the attainable premiums are exactly those in the minimization. The least-squares minimum is attained because the polyhedron's image under the covariance square root is closed. Thus, the pair tables also identify this measure of unequal purchasing power.

For the preceding single exchange in a $k$-fold replica, take any initially supporting premium vector $\delta^0$ at unit-gap prices. The new minimum satisfies
\[
       \frac{g_j}{\sqrt{kN}}\ \le\ \sigma\ \le\
                     \frac{\sqrt{2}\,|\delta^0_j|}{\sqrt{kN}} .
\]
At the original prices, the two exchanged families' bills change by opposite amounts $\delta^0_j$, while every other bill remains unchanged. For the lower bound, pair each changed family with an unchanged copy of its original type. At any admissible prices, each pair's bills differ by $|\delta_j|\ge g_j$. The sum of their squared deviations from a common mean is at least half their squared difference. Because the pairs are disjoint, division by $kN$ gives the lower bound.

In the eight-family district, the minimum is exactly $1/(8\sqrt{k})$. Write $\pi_H,\pi_F\ge1/4$ for the two positive scarcity premiums. Relative to the population mean, the two original groups pay $\pm(\pi_H-\pi_F)/2$ and the two exchanged households pay $\pm(\pi_H+\pi_F)/2$. The variance is $[(4k-1)(\pi_H-\pi_F)^2+(\pi_H+\pi_F)^2]/(16k)$, minimized at $\pi_H=\pi_F=1/4$. At the minimizing prices, only the two families that exchanged reports pay a different bill from everyone else. As the district grows, their population share vanishes, although their bills remain $1/2$ apart. Keeping a common budget for every family still requires moving a quarter of all seats.

With larger tiers, a single exchange can leave other ways to offset unequal bills. Proposition~\ref{prop:distance} in Appendix~\ref{app:distance} gives both the exact number of households needed to eliminate support in a replicated two-tier market of arbitrary width and a market in which every two-family exchange preserves support but a three-family cycle destroys it.

\section{Probabilistic serial, random priority, and three-school tests}\label{sec:mechanisms}

\subsection{Seat design and the choice of allocation rule}

We first compare the probabilistic serial (PS) assignment with other fair assignments under the same seat capacities. Consider three groups with upper rankings $KYZ$, $KZY$, and $YZK$. The first two share the favorite $K$ but choose different schools when it fills. Their fallback rankings are $UVW$, $VUW$, and $WVU$, respectively. Each school has positive capacity. Write $n_i$ for group $i$'s size, $N=\sum_i n_i$, and $Q_H,Q_F$ for the tier totals, with $Q_H+Q_F=N$. Given those totals, the capacities at $K$ and $Y$ determine the seats left at $Z$, and the capacities at $U$ and $W$ determine the seats left at $V$.

\begin{proposition}\label{prop:wide}
For these three rankings and any positive group sizes, PS fails to have equal-income support while some SD-envy-free assignment has it if and only if
\begin{equation}\label{eq:rule-only}
q_U>\frac{n_1Q_F}{N},\qquad q_W\le\frac{n_3Q_F}{N},\qquad
k_1\ \le\ q_K\ <\ k_2,
\end{equation}
where $k_1:=(n_1+n_2)q_Y/n_3$ and $k_2:=(n_1+n_2)Q_H/N$.
At these capacities the district can keep the PS fallback lotteries and support a continuum of fair assignments, including assignments arbitrarily close to PS. Appendix~\ref{app:capacitytable}, Table~\ref{tab:seat-rules}, classifies every capacity design, including those at which no fair assignment has support.
\end{proposition}

The two thresholds have a direct interpretation when the fallback capacities remain fixed, with $U$ above its fans' share and $W$ at or below its fans' share. Type 1 then spends less in the fallback tier than type 2. Fix $q_Y<n_3Q_H/N$ and move seats from $Z$ to $K$. Below $k_1$, $K$ exhausts before $Y$, so under PS type 1 can spend its fallback saving on $Y$ while type 2 takes $Z$. At $k_1$, the two schools exhaust together. From $k_1$ up to but excluding $k_2$, PS gives the first two groups identical upper lotteries, but a fair assignment can transfer some probability of $Y$ from type 3 to type 1 and thereby equalize their bills.

This adjustment also explains why the supported fair assignments in the middle interval are not closed. Along any supported sequence converging to PS, the first two groups' upper probabilities of $Y$ converge to zero. Equating their bills gives
\[
 \frac{p_Y-p_Z}{p_V-p_U}=\frac{x^F_{2V}}{x^H_{1Y}-x^H_{2Y}}\longrightarrow+\infty ,
\]
where $x^F_{2V}$ is type 2's full-lottery probability of $V$ and tends to its strictly positive PS value. The vanishing extra chance at $Y$ must absorb the fallback saving, measured in units of the fallback price difference.

At $k_2$ and above, $K$ can absorb all of its fans' upper-tier probability. If any of these families received another upper school, type 3 would have to receive some $K$. The two types would then each prefer the other's school, requiring opposite price comparisons. Equal budgets therefore require a seat change. If both $U$ and $W$ have more seats than their fans' shares, Table~\ref{tab:seat-rules} rules out support for every upper design.

To express the thresholds in seat counts, let $(n_1,n_2,n_3)=(4,4,4)$ and $Q_H=Q_F=6$, fix $q_Y=1$, and set the fallback capacities at $(U,V,W)$ to $(3,2,1)$. Then $k_1=2$ and $k_2=4$. One seat at $K$ permits PS, whereas two or three permit only fair assignments other than PS. With four seats at $K$, no fair assignment has equal-income support. Moving one seat from $K$ to $Z$ restores support for a fair assignment. Restoring PS along this path takes three transfers. More generally, the largest integer $K$ capacity below $k_j$ is $\lceil k_j\rceil-1$; if that quantity is less than one, no positive $K$ capacity on the path attains the corresponding goal.

At $q_K=2$, the district can change only the upper lotteries while retaining the PS fallback rows $(1/2,0,0)$, $(1/8,3/8,0)$, and $(1/8,1/8,1/4)$. In school order $K,Y,Z$, the change is
\[
\begin{array}{c|ccc|ccc}
 &\multicolumn{3}{c|}{\text{PS upper lottery}}&\multicolumn{3}{c}{\text{supported upper lottery}}\\
 \text{type}&K&Y&Z&K&Y&Z\\ \hline
 1&1/4&0&1/4&1/4&1/16&3/16\\
 2&1/4&0&1/4&1/4&0&1/4\\
 3&0&1/4&1/4&0&3/16&5/16
\end{array}
\]
Thus, $1/16$ of $Y$ moves from type 3 to type 1, offset by the same probability of $Z$ in the other direction, so every upper seat remains cleared. At prices $(5,4,2)$ above and $(0,1/3,11/6)$ below, type 1's fallback bill is $1/8$ below type 2's; its additional $1/16$ chance of $Y$ rather than $Z$ costs exactly $1/8$. Each family therefore spends $15/8$.

Seat redesign provides a second repair. At four $K$ seats, transferring one seat from $U$ to $V$ changes the fallback capacities to $(2,3,1)$ and restores PS without moving an upper seat. At prices $(3,3,2)$ above and $(0,0,1)$ below, all three PS bills are $3/2$. The transfer brings $U$ exactly to its fans' share of the tier.

\subsection{Finite random priority and its replica limit}

Under a random ordering, a family that ranks a school first may reach the front of the queue after its seats have filled. When two rankings occur in a two-school tier, this risk prevents the finite RP lottery from having equal-income support.

\begin{theorem}\label{thm:rp}
\bookmark[level=3,dest=theorem.\thetheorem]{Theorem \thetheorem. Random priority in finite markets}
In a fully allocated market with at least two tiers, each containing one or two schools, the RP assignment has equal-income support if and only if every tier's ranking is unanimous. If some tier has both rankings and PS is compatible, RP has a revealed cycle between two schools and is ordinally inefficient.
\end{theorem}
\begin{proof}
Draw a uniform random ordering of families, each taking its best remaining seat. The $Q_j$ positions assigned to a tier form a uniform subset of the population. Thus all families receive probability $\alpha_j$ in that tier, and their local RP rows depend only on their local ranking: permuting identities within a local type preserves the tier block's distribution. Everyone receives positive probability in a lower tier and hence binds.

First consider a binary tier in which each school has fans. A group of size $n_+>q_+$ spills to its inferior school with positive probability, because a block of size $Q_j\ge q_++1$ can contain $q_++1$ of its fans. At least one group must spill because $Q_j<N$. If both groups spill, there is an immediate two-cycle. Otherwise the nonspilling group has $n_-\le q_-$. A spilling family receives its favorite with positive probability, since it can be first in the block, and its consumption of the inferior school requires the favorite to cost strictly more. The nonspilling group consumes only the cheaper school. Their tier bills are therefore strictly ordered at every admissible price.

In the absence of any two-cycle, write $q_{j,-}$ for the seats at the nonspilling group's favorite. The union of all nonspilling groups over varying binary tiers contains at most $\sum_{j\in J}q_{j,-}<N$ families. Some family pays the higher bill in every varying tier. Another family pays the lower bill in at least one such tier. Unanimous and singleton tiers charge everyone identical amounts. Their totals therefore differ, contradicting equal budgets.

Conversely, when all tiers are unanimous, the full ranking is common, every RP row is identical, and a descending price ladder supports it.

For the final claim, suppose there is no two-cycle. Each varying tier has one nonspilling group, and market clearing pins down the other row. These are exactly the PS rows in Theorem~\ref{thm:affine}; the common rows in unanimous tiers also agree. A compatible PS assignment would then support RP, which has already been ruled out. A two-cycle permits a mutually improving exchange of positive shares.
\end{proof}

For arbitrary tier sizes, the same finite failure holds in a connected two-tier graph with first-choice coverage whenever either tier has at least two schools. RP still gives everyone the same tier masses and gives identical local rankings the same local rows. Equal budgets then imply common tier bills. The cheapest-fan argument in Corollary~\ref{cor:connected} forces every family to receive only its favorite in each tier. Yet a nonsingleton tier has a school with more fans than seats, since $N>Q_\ell$, and its block can contain more fans than seats. Some family therefore spills with positive probability. With two singleton tiers, the identical RP rows are supported. Disconnected rankings can save PS on the binary domain but cannot save RP when rankings disagree.

Finite failure can persist along a sequence whose limit has exact support. In the balanced two-type replica of Appendix~\ref{sec:replica}, Corollary~\ref{cor:rate} gives the exact row distance from RP to the supported PS lottery. For replication factor $k$, it is asymptotic to $1/(4\sqrt{2\pi k})$ and remains positive at every finite $k$. This quantifies the convergence in \citet{CK} for this market.

\subsection{Seat comparisons for arbitrary three-school rankings}\label{sec:threeprices}

The preceding two subsections identify distinct limits of the two familiar mechanisms: first for a fixed three-ranking configuration under PS, then for arbitrary binary-tier profiles under RP. We now turn from this mechanism comparison to a general test for proposed seat designs. With three schools per tier and arbitrary local rankings, the district can use linear feasibility. Only families that rank a highest-priced school first can buy it, and the first-cutoff SD comparisons give all such families the same share. The middle price is the only level at which both expenditure and quantity can vary.

\begin{proposition}\label{prop:linear}
For any number of tiers with at most three schools each and arbitrary local rankings, compatibility and the supporting assignments are characterized by the following finite union of linear systems, using only marginal and pairwise ranking counts. More generally the test selects all compatible assignments that admit support with at most three distinct prices in each tier, even with more schools. Positive answers admit rational prices and lotteries.

With at most three schools per tier and fixed ranking frequencies, existence can also be decided from finitely many signs of polynomials in the within-tier seat shares. Each polynomial is affine in the shares of any one tier when all other tiers are held fixed.
\end{proposition}
\begin{proof}
For each tier, consider an ordered partition of its schools into price levels. Use levels $0,1,2$ for three levels, $0,2$ for two, and $0$ for one. Let $M,T$ denote the schools at levels 1 and 2. A school in $T$ with no local first-choice fan makes the partition infeasible. For ranking $r$ with first choice $o$, put $\beta_r=q_o/n_o^{\rm fav}$ if $o\in T$, and zero otherwise. At an admissible allocation, this is the family's total probability of a level-2 seat. A family consuming such a seat must rank it first, because every better school would have to cost strictly more. The first-cutoff SD inequalities give equal shares to fans of the same first choice, and capacity fixes that share.

Normalize the three price values to $0,g,h$, where $h>g>0$, and use an arbitrary placeholder for an absent level. Write $Y_{ro}=g z_{ro}$. Impose the row and column equations \eqref{eq:localcap} with their right sides multiplied by $g$, the homogeneous SD inequalities \eqref{eq:localeq} on $Y$, and $Y_{ro}=0$ whenever a school preferred to $o$ has a level weakly below that of $o$. Also impose $Y\ge0$ and
\[
             \sum_{o\in T}Y_{ro}=g\beta_r,\qquad
             e_r=h\beta_r+\sum_{o\in M}Y_{ro}.
\]
These restrictions are linear. Use separate $g,h$ in each tier and impose $\Sigma e=0$ from Theorem~\ref{thm:general}; local price translations preserve common bills. A compatible assignment and price vector with one of these price orders satisfies the system after each local minimum price is translated to zero. Conversely, divide each tier's $Y$ by its positive $g$ and set the occupied levels' prices to $0,g,h$. The resulting rows and prices have the specified bill differences and assemble by Theorem~\ref{thm:general}. Common positive rescaling permits $g\ge1$ and $h-g\ge1$ in every tier. Each feasible system therefore has a rational solution, and division by $g$ preserves rationality. Appendix~\ref{app:seatshares} proves the seat-share statement by eliminating the price and lottery variables.
\end{proof}

There are thirteen weak orders of three labeled schools, so testing at most $13^L$ combinations covers $L$ three-school tiers. Corollary~\ref{cor:elicited} gives the corresponding linear test with elicited utilities. For two tiers, Proposition~\ref{prop:linear} also permits direct comparisons of seat shares, including a product of an upper and a fallback share. If only fallback seats move, the feasible designs form a finite union of regions described by linear inequalities and equalities.

A one-seat fallback transfer illustrates the nonlinear seat comparison. Keep the upper rankings of Proposition~\ref{prop:wide}, but change type 3's fallback ranking from $WVU$ to $VWU$. Types 2 and 3 now rank $V$ first, and only type 3 ranks $W$ second. Give each type twenty families and each tier thirty seats. With upper capacities $(10,4,16)$ at $(K,Y,Z)$, fallback capacities $(22,5,3)$ at $(U,V,W)$ cannot finance a fair assignment. Transfer one fallback seat from $U$ to $W$, obtaining $(21,5,4)$. A fair assignment can then be financed even though PS still fails. Every school that was short of its fans' share remains short, and every school with surplus seats retains a surplus.

To balance the upper bills, type 3 must spend more on its fallback than type 2, by more than $3/2$ times the amount by which type 2 outspends type 1 there. With three seats at $W$, the ratio of the two fallback differences stays below $6/5$. With four seats, it can take any value strictly between zero and $8/5$, enough to balance both differences. Appendix~\ref{app:seatshares} derives the boundary as the upper $Y$ and fallback $W$ capacities vary. The boundary is curved, so finitely many affine comparisons of both tiers' shares cannot characterize all seat designs across market sizes with the same type proportions.

\section{Equal tier access and spare capacity}\label{sec:fair}

We first keep all seats allocated while weakening the district's fairness requirement. Each family must have the same probability of entering a given tier. Within a tier, however, families with the same ranking may receive different lotteries and incur different bills. The local bills in Theorem~\ref{thm:general} can therefore depend on more than the local ranking. Section~\ref{sec:slack} restores fairness at every cutoff while allowing seats to remain vacant.

This comparison clarifies the role of local fairness. For given cardinal utilities, \citet{HZ} establish the existence of an equal-income equilibrium when the district imposes no additional rank-cutoff comparisons. Because every other family's assignment is affordable at the common budget, none can strictly SD-dominate a family's chosen lottery. The allocation is also ordinally efficient: under the utilities constructed in Lemma~\ref{lem:reduction}, a weak improvement for a binding family costs at least its original bill, whereas a strict SD improvement costs more. A weak improvement to a sure first choice retains that choice. Summing costs then yields a contradiction, because all positively priced seats already clear.

Under \emph{equal tier access}, every family receives mass $\alpha_\ell$ in tier $\ell$. Suppose that every combination of local first choices across schools and tiers occurs. At any proposed supporting prices, some family ranks a cheapest school first in every tier. Revealed preference then confines that family to its local favorite in every tier, giving the minimum total bill $\sum_\ell\alpha_\ell\min p_\ell$. Equal access and common binding budgets require every family to attain that minimum. Market clearing therefore implies constant prices within each tier and favorite-only local rows. Thus, proportional capacity matching is necessary and sufficient even without within-tier fairness or equal treatment of identical reports.

Under this weaker fairness requirement, ordinary connectedness does less. For four families of each type $AC,AD,BD$ and capacities $(2,4;5,1)$, the following rows support equal tier access:
\[
 (1/3,1/6;1/2,0),\qquad
 (1/6,1/3;5/12,1/12),\qquad
 (0,1/2;1/3,1/6).
\]
At prices $(4,3;0,2)$, each family spends $11/6$, and every revealed comparison holds. Although the two $A$ types have identical upper rankings, they receive different probabilities of $A$. The allocation therefore satisfies equal access. Strong SD-envy-freeness would instead make their upper rows coincide, and connectedness would impose the count balance violated here. Local SD comparisons thus propagate bills through incomplete collections of pairs, whereas the full Cartesian product can force balance from access alone.

\subsection{Equal access and the information in full rankings}\label{sec:access}
Consider $L\ge2$ fully allocated tiers of positive capacity, each with at most two schools, with $\sum_jQ_j=N$ and $\alpha_j=Q_j/N$. Each family receives mass $\alpha_j$ in tier $j$, and prices are common. For this result, let $\mathcal B$ contain the nonsingleton tiers with exact proportional counts at both schools and let $\mathcal D$ contain the remaining imbalanced tiers; singleton tiers contribute a common bill and require no term below. In an imbalanced tier $j\in\mathcal D$, let $C_j$ be the families favoring the scarce school, $q^s_j$ its capacity, and $r_j:=q^s_j/\alpha_j$, the number of full tier-access shares supplied by that school. Thus $0<r_j<|C_j|$. In particular, a unanimous binary tier belongs to $\mathcal D$, with $C_j$ equal to the full population. For $j\in\mathcal B$, let $t_{ij}\in\{0,1\}$ be family $i$'s binary preference indicator and let $\theta_j$ be its population mean. For an imbalanced tier, define the distributions
\[
 P_j=\bigl\{v\ge0:\ \textstyle\sum_i v_i=1,\quad
                    v_i=0\ (i\notin C_j),\quad v_i\le 1/r_j\ (i\in C_j)\bigr\}.
\]
A vector in $P_j$ distributes the total premium for scarce seats among the families who favor them. The upper bound holds because a family cannot attend that school with probability exceeding its total tier access.

\begin{proposition}\label{prop:access}
Equal tier access can be supported at equal incomes if and only if positive $\lambda_j$ and $v^j\in P_j$ for $j\in\mathcal D$, and real $\eta_j$ for $j\in\mathcal B$, satisfy, for every family $i$,
\[
       \sum_{j\in\mathcal D}\lambda_j(v_i^j-1/N)
              +\sum_{j\in\mathcal B}\eta_j(t_{ij}-\theta_j)=0 .
\]
Strong SD-envy-freeness holds for a supported equal-access allocation exactly when every $v^j$ is uniform on $C_j$. In particular, on this domain equal access and identical local lotteries for identical local rankings suffice for full SD-envy-freeness under price support.
\end{proposition}
\begin{proof}
At an imbalanced tier, a scarce favorite cannot be weakly cheaper: every fan would then consume only that school, exceeding capacity. Its price premium $g$ is therefore strictly positive, while other families consume only the cheaper school. Write $x_i$ for family $i$'s scarce-school probability. Market clearing gives $\sum_i x_i=q^s_j$, and access gives $x_i\le\alpha_j$. Thus $v_i^j=x_i/q^s_j$ belongs to $P_j$, while the family's expenditure above the cheap-school baseline is $\lambda_j v^j_i$ for $\lambda_j=q^s_jg>0$. Conversely, every vector and total premium of this form yield valid rows and locally admissible prices.

At exact balance, equal prices make everyone take the favorite. With unequal prices, only fans of the more expensive school consume it, and all must take their full access to clear it. The two favorite bills can then differ by any $\eta_j$. Singleton bills are common. Subtracting population means gives the displayed equations, and the tierwise price translations from the proof of Theorem~\ref{thm:general}, together with Lemma~\ref{lem:reduction}, give individual demand.

Strong SD-envy-freeness equalizes scarce-school probabilities among that school's fans. Conversely, their common row and the cheaper fans' favorite-only row satisfy every local SD comparison. This also covers unanimous tiers.
\end{proof}

A single seat transfer can now destroy equal access. Consider two binary tiers with exactly three groups: families who favor only the upper scarce school, both scarce schools, and only the lower scarce school. Let their positive sizes be $x,y,z$. When both scarcity directions are strict, equal access can be financed if and only if
\[
                              r_H+r_F\le N .
\]
After subtracting the common cheap-school baselines, normalize the resulting positive common bill to one. Each single-scarcity group then pays one in its sole scarce tier. Let $w\in[0,1]$ be the middle group's average share of that bill spent on the upper scarce school. Under any financing, the total premiums are $x+yw$ and $z+y(1-w)$. Because each tier contains a single-scarcity family paying one, Proposition~\ref{prop:access} requires $x+yw\ge r_H$ and $z+y(1-w)\ge r_F$. Conversely, assigning every middle family the common split $(w,1-w)$ attains these bounds whenever they hold. Since $r_H<x+y$ and $r_F<y+z$, the two intervals for $w$ intersect exactly under the displayed inequality.

For example, take eight families of each type $AC,AD,BD$, so that $A$ and $D$ each have sixteen fans. Each tier has twelve seats, and both scarce schools initially have six seats. Then $r_H=r_F=12$, so equal access admits equal-income support. Moving one seat from $B$ to $A$ leaves both favorites scarce but raises the normalized-capacity sum to $14+12>24$. The single-scarcity groups still spend their entire premium in one tier, so families favoring both scarce schools would have to spend more than their common budget. Under full SD-envy-freeness, only the directions of the two imbalances matter before a tier reaches balance. Under equal access alone, the numerical capacities determine the discretion available for distributing bills.

The weaker requirement also changes the information needed to test support. Under strong SD-envy-freeness, families with the same local ranking receive the same local lottery, and pairwise tables suffice by Theorem~\ref{thm:general}. Equal tier access permits different shares of the same scarce school, so financing can depend on a three-way pairing that is invisible in every pairwise table. Consider three binary tiers, each with four seats: one at its designated school and three at the other. With three families of each reported type, writing $1$ and $0$ for the two local preference indicators, compare the populations
\[
 \{100,010,001,111\}\qquad\text{and}\qquad\{000,110,101,011\}.
\]
Every pair of tiers has exactly three families in each of its four cells in both populations. Each designated school has six fans and one seat, so it must be strictly more expensive than the other school. In the first population, a family favoring one designated school receives probability $1/4$ there, whereas a $111$ family receives probability $1/12$ at each designated school. The remaining tier probability, which brings each tier row to $1/3$, goes to the cheaper school. The designated seats clear; with a common local price gap of four, everyone pays one above the cheap-school baseline. Tier translations then yield global support. In the second population, the $000$ families must pay exactly the baseline, whereas market clearing requires someone else to pay strictly more. Thus, once local equal treatment is removed, identical pair tables can lead to opposite conclusions.

\subsection{Spare fallback capacity}\label{sec:slack}
We now restore strong SD-envy-freeness while allowing freely disposable fallback seats. Consider two tiers with $Q_H<N$ and total capacity at least $N$. A slack school has price zero. Every family in an SD-envy-free assignment has positive fallback mass, because all receive the same upper mass and $Q_H<N$. Every upper school is therefore strictly more expensive than a consumed fallback and must fill. Write $\alpha_H=Q_H/N$ and $\alpha_F=1-\alpha_H$. With a connected graph and favorite coverage, existence is equivalent to
\[
 q_h=\alpha_H n_h^{\rm fav}\quad(h\in H),\qquad
 q_f\ge\alpha_F n_f^{\rm fav}\quad(f\in F).
\]
Equal tier bills and a cheapest fan force all consumption in a tier onto minimum-priced schools. Any more expensive school would have positive price and positive capacity, and would therefore have to clear---a contradiction. Thus, favorite-only rows are necessary. Conversely, they clear the upper schools, respect all fallback capacities, and are supported by constant positive upper prices and zero fallback prices.

With disconnected rankings, additional fallback seats can instead eliminate the offset required by a group. Consider two complementary groups with both rankings in each two-school tier. Group 1 favors $C$ over $D$ in the fallback. Let $q_C^\star=\alpha_F n_C^{\rm fav}$ and $q_D^\star=\alpha_F n_D^{\rm fav}$ be the capacities required to give every family its preferred fallback. The attainable signs of group 1's fallback bill relative to group 2's are as follows:
\[
 \begin{array}{c|c}
 \text{sign attainable}&\text{necessary and sufficient condition}\\ \hline
 +&q_C\le q_C^\star\\
 -&q_D\le q_D^\star\\
 0&q_C\ge q_C^\star\ \text{and}\ q_D\ge q_D^\star .
 \end{array}
\]
For a positive difference, local SD requires group 1 to receive strictly more $C$ and $p_C>p_D\ge0$. The $D$ fans then consume only $D$, while positive pricing clears $C$ only among its fans. Hence $q_C\le q_C^\star$. Conversely, if $q_C\le q_C^\star$, assign all $C$ to its fans, allocate the residual to $D$, and set $p_C>p_D=0$. Total capacity is sufficient, and any positive premium is attainable. The negative case is symmetric. For a zero bill difference, $p_C>p_D$ would imply equal $C$ shares. Because $D$ fans consume only $D$, both shares would be zero, leaving positive-price $C$ slack. The same argument rules out $p_D>p_C$. Equal prices force favorite-only rows, which have zero difference exactly under the two inequalities. As in Theorem~\ref{thm:general}, opposite attainable signs or two zeros suffice: raise only the filled upper tier above the fallbacks, leaving slack prices at zero.

Take four $AC$ and four $BD$ families, with $Q_H=(1,3)$ in school order $(A,B)$ and initially $(q_C,q_D)=(2,2)$. The $AC$ families must pay an upper-tier premium. Offsetting it requires a fallback discount for them, equivalently $q_D\le2$. Adding one seat to $C$ preserves compatibility, whereas adding it to $D$ destroys compatibility; $(3,3)$ also fails. At $(2,2)$ and $(3,2)$, the $D$ seats can clear at a positive price while $C$ is free. Once $D$ exceeds its fans' common fallback demand, it cannot finance the required premium. The comparison identifies the specific school capacity on which the offset relies.

\section{Elicited cardinal utilities}\label{sec:cardinal}

The ordinal test asks whether there are prices and a compatible utility profile at which a fair lottery is optimal for every family. Here, instead, we fix measured utilities and require optimality at those values. Ex ante efficiency alone can prevent two families with the same ranking from sharing a lottery. Conditional on common prices, equal incomes can impose additional restrictions even when every reported type has a common utility vector.

For a ranking, its utility chamber is the open set of utility vectors that strictly represent it. Positive affine rescaling allows us to normalize the best and worst schools to utilities one and zero. The measure statements below use Lebesgue measure in the corresponding spaces, or relative Lebesgue measure after this normalization.

\subsection{Independent utilities within a ranking type}

\begin{theorem}\label{thm:cardinal}
\bookmark[level=3,dest=theorem.\thetheorem]{Theorem \thetheorem. Independent utilities within a ranking type}
In a fully allocated market with at least two nonempty tiers of arbitrary sizes, suppose every observed full ranking occurs for at least two families. Let each family's strictly ranking-compatible utilities vary independently throughout its ranking chamber. Exactly one of the following holds.
\begin{enumerate}[label=(\roman*),nosep]
\item There are two tiers and the capacity of each school equals the common tier mass times the number of families who rank it first in that tier. The same SD-envy-free assignment can be supported at equal incomes for every consistent cardinal utility profile.
\item For almost every cardinal utility profile, no SD-envy-free assignment has equal-income support. The profiles admitting one are contained in a finite union of proper algebraic zero sets.
\end{enumerate}
Here ``almost every'' has the measure just specified, including after each family's best and worst utility are normalized to one and zero.
\end{theorem}

\begin{proof}
The common tier order fixes each family's tier masses, and the SD comparisons then give families with identical full rankings identical rows. At supporting prices every household has a positive budget multiplier $\mu_i$, because it receives probability below the first tier. Thus, for any alternative row $y_i$, the demand inequalities give $u_i\cdot(y_i-x_i)\le\mu_i p\cdot(y_i-x_i)$. A weak utility gain must cost at least the original expenditure, and a strict gain must cost more. Since the allocation clears every seat, no feasible trade can raise total expenditure. Support therefore implies ex ante Pareto efficiency at the measured utilities, even when incomes may differ across families.

Consider two families $i$ and $j$ with the same full ranking $r$, whose common row assigns positive probability to three schools $h\succ_r m\succ_r l$. For $k\in\{i,j\}$, write
\[
           \rho_k=\frac{u_k(m)-u_k(l)}{u_k(h)-u_k(l)} .
\]
Ex ante Pareto efficiency requires $\rho_i=\rho_j$. Indeed, if $\rho_i>c>\rho_j$, family $i$ would exchange a small amount of $c[h]+(1-c)[l]$ for the same mass at $m$, while family $j$ would make the reverse exchange. Both families strictly gain, and the positive probabilities on all three schools make the trade feasible. The demand equalities on these consumed schools also give $\rho_i=\rho_j=(p_m-p_l)/(p_h-p_l)$ at common prices, even when the two families have different incomes.

After clearing denominators, equality of the two ratios defines a proper polynomial zero set. The middle utility can vary while preserving the ranking and the endpoint utilities, including under best--worst normalization. There are only finitely many such family pairs and school triples. Outside the union of these zero sets, the common row of every ranking type contains at most two schools.

Every nonempty tier gives every family positive mass. Hence there are exactly two tiers, and each family consumes one school in each. Fix a family and its local favorite $o$. Since $o$ has positive capacity and the tier clears, some row assigns its entire tier mass to $o$. The first family's first-cutoff comparison then requires it to assign its entire tier mass there as well. Applying this argument to every family yields favorite-only rows. A positive-capacity school without local fans cannot clear, and the remaining capacities must be proportional to the numbers of local fans.

Conversely, under these counts assign every family its tier masses at its two local favorites. Set all first-tier prices to one, all second-tier prices to zero, and the common income to $\alpha_H$. Every family then buys the largest affordable first-tier mass at its favorite first-tier school and the residual at its favorite second-tier school, for every strictly ranking-compatible utility profile.
\end{proof}

Families would make this trade before the lottery is drawn. Equal treatment by ranking and ex ante efficiency alone therefore require equal utility ratios across three consumed schools, a tension illustrated by \citet[p.~579]{BE25}. \citet{Zhou} studies symmetry, Pareto optimality, and strategy-proofness at the assignment-rule level. Theorem~\ref{thm:cardinal} combines the shared-lottery restriction with tier clearing to identify the exceptional seat designs for a fixed population.

\subsection{Testing the district's elicited utilities}
With elicited utilities, it is useful to distinguish testing a specified lottery from searching over lotteries. The next criterion concerns a fixed lottery; Corollary~\ref{cor:elicited} then considers the district's choice of lottery when tiers have at most three schools.

Fix a clearing candidate $X$ that gives every family positive probability below the first tier, and let $u_i$ strictly represent family $i$'s ranking. Write $v_{io}=u_i(o)-u_i\cdot x_i$. At each school $o$, choose a recipient $h(o)$ with $x_{h(o)o}>0$. Then $X$ has equal-income support at these utilities if and only if there are positive household weights $\lambda_i$ such that
\begin{equation}\label{eq:elicitedfixed}
             \lambda_i v_{io}\ \le\ \lambda_{h(o)}v_{h(o)o}
                    \quad\text{for all $i,o$},
             \qquad \text{with equality if }x_{io}>0.
\end{equation}
Every row binds, so the demand dual in Lemma~\ref{lem:reduction} has a strictly positive budget multiplier. Let $\lambda_i$ be its reciprocal. Centering the dual inequalities at the consumed lottery gives $p_o-b\ge\lambda_i v_{io}$, with equality on the support of $x_i$, and hence yields \eqref{eq:elicitedfixed}. Conversely, set $p_o-b$ equal to the common recipient value at school $o$ and choose $b$ large enough to make the common income and all prices nonnegative. For every affordable lottery $y$,
\[
 \lambda_i\bigl(u_i\cdot y-u_i\cdot x_i\bigr)
 \le (p-b\one)\cdot y\le0,
\]
which proves optimality of $x_i$. On the binary-tier (Section~\ref{sec:binary}) and opposite-ranking (Section~\ref{sec:opposite}) domains, fairness and market support select PS as the only candidate; in those cases \eqref{eq:elicitedfixed} is an existence test at the elicited utilities.

Because \eqref{eq:elicitedfixed} is homogeneous in $\lambda$, one reference weight can be normalized to one. Once utilities are specified, the remaining conditions form a linear feasibility test.

The weights can also be eliminated with a difference-constraint graph. Replace each equality in \eqref{eq:elicitedfixed} with two inequalities, set $z_i=\log\lambda_i$, and use families as the graph's vertices; fixing one $z_i=0$ fixes the otherwise irrelevant common scale. For a comparison $\lambda_i a\le\lambda_h d$, the sign order $-<0<+$ implies that a strictly larger sign on the left is impossible, whereas a smaller sign or two zeros impose no restriction. If both entries are positive, impose $z_i-z_h\le\log(d/a)$; if both are negative, impose $z_h-z_i\le\log(|a|/|d|)$. A constraint $z_v-z_w\le c$ for family vertices $v,w$ is represented by an arrow $w\to v$ of length $c$.

Provided no comparison has a forbidden sign, the remaining comparisons are feasible exactly when the graph has no directed cycle of negative total length. Necessity follows by summing around a cycle. Conversely, add a source with zero-length arrows to every family vertex, use its shortest-path distances as $z$, and translate them to set the reference value to zero; exponentiation recovers positive weights. Thus, the fixed-lottery test depends only on the signs and ratios of utility gaps at a school.

When the district is free to choose the lottery, both recipients and utility gains relative to the assignment can change. Proposition~\ref{prop:linear} provides a way to search over these choices at the measured utilities.

\begin{corollary}\label{cor:elicited}
Maintain full allocation and clearing of all schools. Suppose each tier has at most three schools, allow all local rankings, and fix a utility vector strictly representing each family's ranking. Whether \emph{some} SD-envy-free assignment has equal-income support is characterized by a finite union of linear systems, without specifying a candidate assignment in advance. For rational utilities this gives an exact decision procedure, and all supported fair assignments can be recovered. For larger tiers, the same formulation recovers the supported fair assignments that use at most three distinct price levels per tier.
\end{corollary}
\begin{proof}
Start from the finite systems of Proposition~\ref{prop:linear} and choose a possible consumed set for each local ranking. Impose $Y_{ro}=0$ outside that set. Retain each tier translation $c_j$ as a variable: according to its local price level, a school's actual price is $p_o=c_j$, $c_j+g_j$, or $c_j+h_j$. Require $p_o\ge0$ and impose $\Sigma e=0$ on the relative bills from Proposition~\ref{prop:linear}. The common income is the common relative bill plus $\sum_j\alpha_j c_j$. For each family, add a real $\gamma_i$, a positive $\lambda_i$, and impose
\[
       p_o\ge\gamma_i+\lambda_i u_i(o)\quad\text{for every school }o,
       \qquad p_o=\gamma_i+\lambda_i u_i(o)
                    \quad\text{on its chosen sets}.
\]
These restrictions are linear because utilities are given and the consumed sets are fixed within each system. Any supported assignment supplies its consumed sets, prices, and reciprocal demand multipliers. Conversely, set $x_{io}=Y_{r o}/g_j$ in tier $j$ for local report $r$, and use the common total bill as income. At these prices the chosen lottery attains the dual upper bound on expected utility over all affordable lotteries. Extra zero shares inside a chosen set cause no difficulty. Taking the union over consumed sets and local price orders gives the stated equivalence, including cases in which PS fails. A common positive rescaling permits replacing strict scale inequalities with unit lower bounds. The construction pairs every elicited utility vector with its reported ranking.
\end{proof}

The opening district makes the distinction between individual and equal incomes explicit. Fix one utility vector per type, including across replicas. Consider complementary groups $AC$ and $BD$ with $\kappa_H<\theta<\kappa_F$ as in Section~\ref{sec:binary}. Their probabilities of receiving their respective scarce favorites are $x_A=\alpha_H\kappa_H/\theta$ and $x_D=\alpha_F(1-\kappa_F)/(1-\theta)$. Both groups consume $B,C$ with positive probability. Let
\[
 \rho_A=\frac{u_{AC}(A)-u_{AC}(B)}{u_{AC}(B)-u_{AC}(C)},\qquad
 \rho_D=\frac{u_{BD}(D)-u_{BD}(C)}{u_{BD}(B)-u_{BD}(C)} .
\]
At these utilities a compatible assignment exists exactly when
\[
                              x_A \rho_A=x_D \rho_D .
\]
Normalize $p_C=0$ and $p_B=1$. The consumed triples force $p_A=1+\rho_A$ and $p_D=\rho_D$, with $0<\rho_D<1$. Each group's unconsumed school satisfies its demand inequality: $AC$ ranks $D$ below $C$ but $p_D>p_C$, while $BD$ ranks $A$ below $B$ but $p_A>p_B$. Each type can buy its lottery with an individually chosen income at these prices. Their bills are $\alpha_H+x_A \rho_A$ and $\alpha_H+x_D \rho_D$, and equality is sufficient by \eqref{eq:elicitedfixed} as well as necessary.

With heterogeneous utilities within either group, the same calculation requires the corresponding ratio to agree across all members. In the eight-family example, $x_A=x_D=1/4$, so the data require exactly $\rho_A=\rho_D$. Even with a single utility function per type, the cross-tier offset imposes one scalar restriction on independently specified intensities.

\subsection{Common prices and the additional equal-income restriction}\label{sec:utilitydimension}
We now compare the restrictions imposed by common prices with the additional requirement that expenditures coincide. Maintain full clearing and fix an SD-envy-free assignment $X$ admitting ordinal equal-income support. Give each reported type one utility vector. Fixing $X$ provides a complete existence test whenever fairness and market support identify a unique candidate, as on the binary and opposite-ranking domains.

Write $S_t$ for the support of type $t$'s row and choose two consumed anchors $h_t\succ_t l_t$. Since every tier has positive mass, each row contains at least two schools. Restrict attention to the corresponding normalized utility chamber, with $u_t(l_t)=0$ and $u_t(h_t)=1$. Compare the two price spaces
\[
 V_{\mathrm{ind}}=\R^m,\qquad
 V_{=}=\{p:(x_t-x_s)\cdot p=0\text{ for every }t,s\}.
\]
Here the first permits type-specific incomes and the second requires all types to spend the same income. For $A\in\{\mathrm{ind},=\}$, let $\mathcal P_A\subseteq V_A$ impose the strict price inequalities revealed by the support. Price translations permit working with real prices. For the consumed schools other than the anchors, define
\[
 F_{to}(p)=\frac{p_o-p_{l_t}}{p_{h_t}-p_{l_t}},\qquad
 d_X=\sum_t(|S_t|-2),\qquad
 r_A=\max_{p\in\mathcal P_A}\operatorname{rank}\bigl(DF(p)|_{V_A}\bigr).
\]

For an exact support pattern $S=(S_t)_t$, let $\mathcal X(S)$ be the set of fair clearing assignments with those positive entries. Let $\mathcal P_{\rm end}(S)$ contain the prices satisfying the revealed comparisons of $S$ for which some $X\in\mathcal X(S)$ equalizes all bills. These assignments share the anchors and price map $F$. Put $d_S=\sum_t(|S_t|-2)$, and let $r_{\rm end}(S)$ be the largest local dimension attained by $F(\mathcal P_{\rm end}(S))$.

\begin{proposition}\label{prop:dimension}
In the product of the normalized strict utility chambers, the set of utilities supporting $X$ at common prices has codimension $d_X-r_{\mathrm{ind}}$ when incomes can vary by type, and $d_X-r_{=}$ when incomes must coincide. Thus equating incomes adds $r_{\mathrm{ind}}-r_{=}$ independent restrictions in the sense of dimension. In either case the set has interior exactly when its codimension is zero, and otherwise has measure zero. For a fixed assignment, each rank equals the size of the largest Jacobian minor that is not identically zero in linear coordinates on the corresponding price space.

If the district may choose the assignment within a fixed pattern $S$ admitting equal-income support, the codimension becomes $d_S-r_{\rm end}(S)$. For each ordinally supported $X$ with this pattern, $r_{=}(X)\le r_{\rm end}(S)\le r_{\rm ind}$.
\end{proposition}
\begin{proof}
All rows bind. On consumed schools, demand equalities require the $d_X$ remaining normalized coordinates to equal $F(p)$. With individual incomes, set every type's budget equal to its own bill. With equal incomes, the equations defining $V_{=}$ already impose this restriction. A common translation makes prices and incomes nonnegative in either case.

For every admissible price, the construction in Lemma~\ref{lem:reduction} places unconsumed utilities strictly below their dual upper bounds while preserving the strict ranking. After normalization, these coordinates range over an open set, and a small open ball remains feasible as prices vary near the chosen vector. They therefore cause no further loss of dimension.

Every denominator is positive. The image of the resulting smooth semialgebraic map has dimension equal to its maximum differential rank on the relatively open, nonempty price domain. A maximum-rank neighborhood attains that dimension by the constant rank theorem, while a finite smooth rank stratification supplies the matching upper bound \citep{BPR}. After clearing denominators, a nonzero polynomial minor cannot vanish on a relatively open subset of $V_A$. This proves the fixed-assignment formulas. For the district's endogenous choice of assignment, $\mathcal P_{\rm end}(S)$ is the projection of the semialgebraic pairs $(X,p)$ satisfying fairness, clearing, the exact support, price comparisons, and equal bills. Decompose this price set into finitely many smooth pieces on which $F$ has constant rank. On each piece, the image dimension equals that rank, so the largest such rank is precisely the local image dimension $r_{\rm end}(S)$ defined above. Taking it together with the same open choices of unconsumed utilities gives the stated codimension. The rank bounds follow from inclusions of the corresponding price images. Interior and measure follow from semialgebraicity.
\end{proof}

In the opening district, the two groups consume $A,B,C$ and $B,C,D$. With $p_C=0$ and $p_B=1$, the two ratios can vary independently at individual incomes. Equating expenditures leaves one degree of freedom, so $d_X=r_{\mathrm{ind}}=2$ and $r_{=}=1$. The entire codimension therefore comes from equal incomes. By contrast, with two types on disjoint favorite-only supports in three balanced binary tiers, both consumed ratios vary independently even with equal incomes. Vary the prices on one support at a time and translate all three together to restore its bill. Small changes preserve the strict inequalities. In this case, $d_X=r_{\mathrm{ind}}=r_{=}=2$. Independently varying families within each type would still face Theorem~\ref{thm:cardinal}.

The district may instead adjust the lottery after measuring utilities. Consider six families with ranking $ABC/DE$ and six with $BCA/ED$, upper seats $(1,2,3)$, and fallback seats $(3,3)$. Every family has probability $1/2$ in each tier. Let $\tau$ be the number of seats at $B$ assigned to the first group. In school order $A,B,C,D,E$, the two groups must receive the following seat totals in any supported fair assignment:
\[
 (1,\tau,2-\tau,3,0),\qquad(0,2-\tau,1+\tau,0,3),
 \qquad \tfrac12\le \tau\le1 .
\]
If type 2 received $A$, type 1 would receive some $B$ or $C$, and the two purchases would require opposing price comparisons. The same argument assigns balanced fallback seats to their respective fans. Type 1's cutoff $\{A,B\}$ requires $1+\tau\ge 2-\tau$, and type 2's first cutoff requires $2-\tau\ge \tau$. The remaining cutoffs hold throughout. PS has $\tau=1/2$ because one unit of $B$ remains for the two groups to split after $A$ fills.

Both types consume $B$ and $C$. Normalize both utility scales and the price scale to one at $B$ and zero at $C$. Demand equality then makes the price of each consumed school equal to its recipient's normalized utility there. Write $\nu_A=u_1(A)$, $\nu_D=u_1(D)$, and $\nu_E=u_2(E)$, so the normalized prices are $(\nu_A,1,0,\nu_D,\nu_E)$. Equal bills require
\[
                  \nu_A+3(\nu_D-\nu_E)=2(1-\tau).
\]
For fixed $\tau$, this is one independent restriction on the measured utilities, including at PS and at the opposite endpoint. When the district may vary $\tau$, equal-income support is equivalent to
\[
                0\le \nu_A+3(\nu_D-\nu_E)\le1,\qquad u_2(D)\le \nu_D
\]
within the two normalized strict-ranking chambers. On this interval, $\nu_A>1$ implies $\nu_D<\nu_E$. Hence $u_1(E)<\nu_D<\nu_E$ and $u_2(A)<0<\nu_A$ already satisfy their dual upper bounds; the displayed condition is the only remaining dual inequality. Conversely, these inequalities determine a feasible $\tau$ and place every unconsumed school at or above its utility in price. A common translation makes prices nonnegative while preserving equal bills and optimality.

For every fixed $\tau$, take $\nu_A=2$, $\nu_D=-1$, $\nu_E=-1+2\tau/3$, $u_1(E)=u_2(D)=-2$, and $u_2(A)=-1/4$. The dual inequalities at unused schools are strict, so all nearby utility profiles work at individual incomes. Equal incomes impose exactly one restriction at fixed $\tau$. At $\tau=3/4$, both bounds on $\nu_A+3(\nu_D-\nu_E)$ are also strict. Small independent changes in all six free type-utility coordinates preserve support when the district adjusts $\tau$. The three consumed coordinates $(\nu_A,\nu_D,\nu_E)$ therefore give $d_S=r_{\rm ind}=r_{\rm end}(S)=3$, while $r_{=}(X(\tau))=2$ for every fixed $\tau$. This open set concerns one utility vector per type; Theorem~\ref{thm:cardinal} permits the six families within each type to vary independently.

\section{Conclusion}
To finance a school lottery, a district must consider a family's popular schools and its fallbacks together. Fairness at every rank cutoff ties each local ranking to one lottery and hence one bill. With all seats filled, counts of rankings reported together in pairs of tiers then suffice to assess any seat design. A district that promises only equal chances of entering each tier has more discretion over the schools families receive there, but it may need more detailed household records to tell whether every family would choose its lottery at common prices and equal budgets.

In the eight-family district, two families exchanging their fallback rankings leave demand at every school unchanged. The exchange changes who bears the premiums. One family now pays at both scarce schools, while another pays at neither. Restoring equal budgets in any replica requires moving a quarter of the seats. A tier with three schools can give the district another way to restore equal budgets. The district can sometimes keep every seat in place and change which families receive a chance at their second choice.

\Needspace{10\baselineskip}
\appendix
\phantomsection
\addcontentsline{toc}{part}{Appendix}
\begin{center}
  {\Large\bfseries Appendix\par}
\end{center}
\section{Capacity redesign and directed cycles}\label{app:cycles}
We give a reduction showing that deciding whether at most $K$ transfers suffice is NP-complete when the number of binary tiers is unrestricted. Given a directed graph $(V,E)$, create two tiers, $v^+$ and $v^-$, for each vertex and one tier for each edge. Every tier has two schools. The baseline profile selects bit 1 in every minus tier and bit 0 elsewhere. For each vertex, add a profile that switches both its plus and minus bits relative to the baseline. For each edge $e=(u,v)$, add a profile that switches $u^-$ from 1 to 0 and $v^+$ and $e$ from 0 to 1. The common-bill requirement for these profiles becomes
\[
                 \delta_{v^+}=\delta_{v^-}=\lambda_v,\qquad
                 \delta_e=\lambda_u-\lambda_v.
\]

Each coordinate varies across profiles. If there are $n_{\rm typ}=1+|V|+|E|$ profiles and $L=2|V|+|E|$ tiers, give each profile $2L$ families and each tier $2n_{\rm typ}$ seats. The proportional target for a tier's designated school is twice the number of profiles with bit 1 there, and hence lies between $2$ and $2n_{\rm typ}-2$. Set every vertex tier at balance. Each edge bit has target two; assign it one seat. All capacities are positive and sum to $N=2L n_{\rm typ}$.

Each retained edge imposes $\lambda_u>\lambda_v$. Balancing that edge costs one transfer and removes its premium. By Theorem~\ref{thm:repair}, an optimal solution balances a subset of the edge tiers. The remaining inequalities are feasible precisely when the remaining graph is acyclic, in which case a reversed topological order supplies node values. Thus, the transfer cost equals the minimum number of edges hitting every directed cycle. The construction has polynomial size even when households are listed individually. The feedback arc set problem is NP-complete \citep{Karp}. Membership in NP follows by specifying the new seat counts and checking the linear feasibility test of Theorem~\ref{thm:affine} in polynomial time.

\section{Report rearrangements in wider tiers}\label{app:distance}

Consider two tiers of arbitrary sizes and an initially compatible population with component partition $\pi$. Hold upper reports fixed and permute lower reports across families. We measure distance by the number of families whose actual lower ranking changes. For a two-sided partition $P$ of the labeled local rankings, let $F(P)$ hold if local rows satisfying \eqref{eq:localcap}--\eqref{eq:bill} assign a common upper bill to all upper rankings in each block, a common fallback bill to all fallback rankings in that block, and the same sum of the two bills across blocks. The same local lotteries and prices also work for any finer two-sided partition. For a coarsening $P$ of $\pi$, let $h(P)$ be the number of original components lying in blocks that merge two or more original components.

\begin{proposition}\label{prop:distance}
In every proportional replica of order $k\ge2$, the smallest number of changed households that can destroy compatibility is $\min_{P\succeq\pi:\,\neg F(P)}h(P)$, with $+\infty$ for an empty minimum. If finite, this number is between two and the original number of components.
\end{proposition}
\begin{proof}
Join the edges of the original graph with those of an incompatible rearrangement. The resulting partition $P$ coarsens both component partitions. If $F(P)$ held, the new population would be compatible.

At each original component, the numbers of reports crossing out and in must match because both margins are fixed. Every component incident to a crossing therefore sends at least one report, for a cost of at least $h(P)$.

Conversely, in each merged block select one household from every constituent original component and rotate their fallback reports in a single cycle. Each original edge remains present because at least two copies were available. The resulting partition is exactly $P$, at cost $h(P)$. Proportional replication scales both counts and capacities, so it leaves the feasible local lotteries and the condition $F(P)$ unchanged. This proves the assertion, including the infinite case.
\end{proof}

To see why every two-family exchange can preserve compatibility whereas a three-family cycle destroys it, consider three groups of four families each. In the upper tier, the groups rank $DCAB,ADBC,CBAD$, and capacities in alphabetic order are $(1,2,1,2)$. Their fallback orders are $KYZ,YZK,ZKY$, with two seats each. The favorite-only fallback rows permit an arbitrary bill for each group after a price translation when necessary. Whenever two groups exchange reports, their upper bills must agree. For every pair, the following upper prices and scaled lotteries clear the seats and satisfy the local SD comparisons and revealed price inequalities. The lotteries and bills in the table are multiplied by four.
{\small
\[
\begin{array}{c|c|ccc|c}
\text{pair}&p_H&z_1&z_2&z_3&\text{bills}\\ \hline
12&(4,0,2,3)&(0,0,0.5,1.5)&(1,0.5,0,0.5)&(0,1.5,0.5,0)&(5.5,5.5,1)\\
13&(3,0,3,2)&(0,0.5,0,1.5)&(1,0.5,0,0.5)&(0,1,1,0)&(3,4,3)\\
23&(3,0,4,2)&(0,0.5,0,1.5)&(1,0.5,0,0.5)&(0,1,1,0)&(3,4,4)
\end{array}
\]}
The first row of the table also supports the original matching of groups. A three-household cycle connects all three groups. If upper bills were equal, $B$ would have to be the unique lowest-priced school. Indeed, if any other school were cheapest, a family ranking it first could buy only that school. Equal upper bills would then force every purchase to occur at the minimum price. Because every school clears, all upper schools would have that price and every family would buy only its favorite, leaving the seats at $B$ unfilled.

Normalize $p_B$ to zero. Group 3 can consume only $C,B$, and group 2 cannot consume $C$. If $p_D\ge p_A$, group 2 cannot consume $D$; group 1 takes both units of $D$ and pays more than group 2, which takes one $A$ and one $B$.

If $p_A>p_D$, only group 2 can take $A$. It takes one unit of $A$ and some $d\in[0,1]$ units of $D$, leaving $2-d$ units of $D$ for group 1. Group 2's SD comparison at the $A,D$ cutoff gives $1+d\ge2-d$. If group 1 consumes no $C$, it pays $(2-d)p_D<p_A+dp_D$. Otherwise, $p_D>p_C$, and group 1 pays at least $p_D$, more than group 3's bill of at most $p_C$. Thus, the three bills cannot all coincide.

\section{Financing with three schools}\label{app:three}

\subsection{Seat counts for three paired rankings}\label{app:capacitytable}

Table~\ref{tab:seat-rules} gives the full classification. In the upper tier, the cutoffs compare the seats at $K$ with its fans' demand and the seats at $Y$ with demand from groups 1 and 3. In the fallback tier, if group 3 cannot fill $W$, the division of the remaining $U,V$ seats between the first two groups matters.

\begin{table}[htbp]
\centering\small
\caption{When the three ranking pairs in Proposition~\ref{prop:wide} admit equal budgets. Each condition is necessary and sufficient in its row.}\label{tab:seat-rules}
\smallskip
\setlength{\tabcolsep}{4pt}
\renewcommand{\arraystretch}{1.12}
\begin{tabular}{@{}p{0.22\linewidth}p{0.36\linewidth}p{0.36\linewidth}@{}}
\toprule
Fallback seat shares & A supported fair assignment exists & PS is supported\\
\midrule
$s_W>\pi_3$ & $u=u_*$ and $(a\ge1\text{ or }y\le \pi_3a)$ & $u=u_*$ and $(a\ge1\text{ or }y\le \pi_3a)$\\
$s_W\le \pi_3,\ u<\pi_1$ & $a<1,\ y\ge T$ & $a<1,\ y\ge T$\\
$s_W=\pi_3,\ u=\pi_1$ & All upper seat shares & All upper seat shares\\
$s_W<\pi_3,\ u=\pi_1$ & $a\le1$ & $a\le1$\\
$s_W\le \pi_3,\ u>\pi_1$ & $a<1,\ y\le T$ & $a<1,\ \pi_3a<y\le T$\\
\bottomrule
\end{tabular}
\par\smallskip\begin{minipage}{.96\linewidth}\small
Groups 1, 2 and 3 rank $KYZ/UVW$, $KZY/VUW$ and $YZK/WVU$, respectively, with upper schools listed first. Group $i$ has population share $\pi_i=n_i/N$. The within-tier shares $k,y,u,s_W$ refer to schools $K,Y,U,W$, respectively. The thresholds are
\[
 a=\frac{k}{\pi_1+\pi_2},\qquad T=\pi_3+\pi_1(1-a),\qquad
 u_*=\frac{\pi_1(1-s_W)}{\pi_1+\pi_2}.
\]
\end{minipage}
\end{table}

\begin{proof}[Proof of Proposition~\ref{prop:wide} and Table~\ref{tab:seat-rules}]
Condition each row on entering its tier and multiply local prices by the common tier probability. The rows then sum to one, while each family's tier bill is unchanged. Write $E_i,L_i$ for upper and fallback bills. Theorem~\ref{thm:general} requires the same pair $(\delta,\eta)$ to be attainable both above, as $(E_1-E_2,E_3-E_2)$, and below, as $(L_2-L_1,L_2-L_3)$.

We first characterize the upper-tier bills. A $K$ fan consuming $Y$ or $Z$ and a type 3 family consuming $K$ would require opposite price comparisons. If $a\ge1$, the first two groups therefore consume only $K$ and $\delta=0$. At $a=1$, the price of $K$ is unrestricted, and $\eta$ can have either sign or be zero. At $a>1$, type 3 receives all three schools, with $p_Y>p_Z>p_K$, so only $\eta>0$ is possible. These are also the PS rows.

For $a<1$, type 3 receives no $K$ and first-cutoff fairness gives each $K$ fan a share $a$. In the order $K,Y,Z$ the three rows are
\[
 (a,b,1-a-b),\qquad(a,c,1-a-c),\qquad(0,d,1-d).
\]
In addition to nonnegativity and clearing $\pi_1b+\pi_2c+\pi_3d=y$, the SD conditions are $c\le b\le d\le a+b$. Put $P=p_Y-p_Z$ and $R=p_K-p_Z$. Then $\delta=(b-c)P$ and $\eta=(d-c)P-aR$.

A positive $\delta$ requires $P>0$, $c=0$, $b>0$, and $R>P$. Hence $y\le T$ and $\eta<\delta$.

For $\pi_3a<y\le T$, take $b=(y-\pi_3a)/(\pi_1+\pi_3)$ and $d=a+b$. These are the PS shares when groups 1 and 3 consume $Y$ together after $K$ fills. For $y\le \pi_3a$, choose any sufficiently small $b>0$ and set $d=(y-\pi_1b)/\pi_3$. The rows satisfy all cutoffs and converge as $b\downarrow0$ to the PS rows with $b=c=0$. Thus $\delta>0$ is attainable exactly when $y\le T$, and under PS exactly when $\pi_3a<y\le T$. In either construction, choose $P=\delta/b$ and raise $R$ to attain any sufficiently negative $\eta$ at that $\delta$.

A negative $\delta$ requires $P<0$. Groups 1 and 3 prefer $Y$ to the more expensive $Z$, so $b=1-a$, $d=1$, and $c=(y-T)/\pi_2$. This is feasible exactly when $y\ge T$. Positive $Z$ capacity gives $c<b$, and group 2's consumption of $Z$ requires $R>0$.

PS yields these rows because, after $K$ fills, $Z$ runs out no later than $Y$. Now $\eta-\delta=a(P-R)<0$. Every negative $\delta$ is attainable, with $\eta$ arbitrarily negative at fixed $\delta$. At $y=T$, both signs of $\delta$ are available at the same PS rows.

For $\delta=0$, a tie $P=0$ forces $b=1-a$, $d=1$, and $c=0$, giving $y=T$ and $\eta=-aR<0$. If $P\ne0$, then $b=c$. A negative $P$ would leave no consumer of $Z$. A positive $P$ requires $b=c=0$, which is feasible exactly when $d=y/\pi_3\le a$. At these PS rows, $R,P>0$ allow $\eta=dP-aR$ to take every real value. Overall, $\delta\ne0$ implies $\eta<\delta$. With either PS or free choice of rows, $(0,\eta)$ with $\eta>0$ is attainable exactly when $a\ge1$ or $y\le \pi_3a$, and some $\eta<0$ is attainable exactly when $a\le1$.

We now characterize the fallback bills. Groups 1 and 2 share the same top-two set $\{U,V\}$ and therefore the same probability of $W$. If that probability is positive, $p_U,p_V>p_W$ and group 3 takes only $W$. Market clearing then requires $s_W>\pi_3$, and conversely. In this case, groups 1 and 2 each have $r_{UV}=(1-s_W)/(\pi_1+\pi_2)$ left for $U,V$.

If $u<\pi_1r_{UV}$, group 1 must take some $V$, forcing $p_U>p_V$ and keeping group 2 out of $U$. If $u>\pi_1r_{UV}$, group 2 must take some $U$ and $p_V>p_U$. In both cases, the group with the scarce favorite spends strictly more. At equality, both groups take $r_{UV}$ at their own favorites. Since $L_1>L_3$, the fallback requires $\eta>\delta$, which the upper tier can meet only at $\delta=0,\eta>0$. This is possible exactly at $u=u_*$, where the PS rows and $p_U=p_V>p_W$ attain every such pair.

When $s_W\le \pi_3$, groups 1 and 2 receive no $W$, and group 3 gets $\omega=s_W/\pi_3$ at $W$. If $u<\pi_1$, group 1 takes some $V$, forcing $p_U>p_V$. It gets all $U$, group 2 takes only $V$, and group 3 spends its remaining probability on $V$. Under PS, the $U$ and $W$ fans finish any remaining time at $V$, giving these same rows. Hence $\delta<0$ is necessary, and every negative $\delta$ is possible. Independently, $\eta=\omega(p_V-p_W)$ can be any negative number for $\omega<1$ and any real number for $\omega=1$.

At $u=\pi_1$, group 1 takes only $U$ because giving $U$ to another group and $V$ to group 1 requires opposite price comparisons. Group 2 again takes only $V$. Now $\delta$ is arbitrary, and the same conditions on $\eta$ apply.

Finally, if $s_W\le \pi_3$ and $u>\pi_1$, group 2 or 3 takes some $U$ and prefers $V$, forcing $p_V>p_U$. Group 1 takes only $U$, and group 2 receives positive $V$ by the first-cutoff comparison, so $\delta>0$.

The fallback PS rows can be retained. While group 3 consumes $W$, the other groups have enough $U,V$ to avoid $W$, and only group 1 consumes $U$ while $V$ is available. Thus group 1 receives only $U$, group 2 receives positive $V$ and no $W$, and group 3 receives positive $W$. Set $p_U=0$, choose $p_V$ for the desired $\delta>0$, and raise $p_W>p_V$. This attains every sufficiently negative $\eta$ at that $\delta$. The same is true above whenever $\delta>0$ is available. The two tiers can therefore finance the same pair of differences.

Intersecting the requirements gives Table~\ref{tab:seat-rules}. Its last row is the only one in which the two columns differ. Since $\pi_3a<T$ for $a<1$, this difference is exactly \eqref{eq:rule-only} in seat counts.

The construction with $b\downarrow0$ retains the fallback PS rows and permits new prices at each $b$, proving the claimed continuum and convergence. Along the transfer path in the text, $y<\pi_3$ gives $0<k_1<k_2<Q_H-q_Y$. Below $k_1$, the supported PS rows also admit nearby supported alternatives. Increase the positive PS value of $b$ slightly and reduce $d$ by $\pi_1/\pi_3$ times that increase. All cutoffs hold because $b<d=a+b<1$ there.
\end{proof}

\subsection{Direct comparisons of seat shares}\label{app:seatshares}

\begin{proof}[Proof of the seat-share claim in Proposition~\ref{prop:linear}]
Let $s^\ell_o=q_o/Q_\ell$ and fix the frequencies of the rankings. Use conditional rows $z_r$ of mass one and effective prices $\alpha_\ell p_{\ell o}$, so the resulting bills are the actual tier expenditures. For each price order, arrange for all seat shares of a tier to enter a single column of a linear system.

For three distinct price levels, let $B,M,T$ denote the bottom-, middle-, and top-priced schools. Translate the effective prices to $0,g,h$ with $h>g>0$. Write $f_T$ for the population share ranking $T$ first. If $f_T=0$, this price order cannot clear. Otherwise, each such fan gets conditional probability $\beta=s_T/f_T$ at $T$, by the first-cutoff argument in Proposition~\ref{prop:linear}. Set $A_{ro}=gz_{ro}$ and $t=h\beta$. The bill of type $r$ and the price restrictions become
\[
 e_r=t\,\one_{\{r\ \mathrm{ranks}\ T\ \mathrm{first}\}}+A_{rM},
 \qquad g>0,\qquad t-\beta g>0.
\]
The rows of $A$ are nonnegative, sum to $g$, obey all homogeneous SD comparisons, and vanish on ineligible schools. If $f_r$ is the share of families with ranking $r$, clearing requires $\sum_r f_r A_{ro}=g s_o$. These constraints recover $z=A/g$ and $h=t/\beta$. Each coefficient that depends on seat shares is affine in those shares and multiplies the same variable $g$. With two prices $0,g$, the bill is the sum of $A_{ro}$ over the high-priced schools. With all prices equal, take the effective price zero, set $e_r=0$, and retain any $g>0$ for the row constraints. The same column property holds in both cases.

The equal-total-bill constraints add no capacity coefficients. By a common positive rescaling, every strictly positive quantity $g$ or $t-\beta g$ can be required to be at least one. Adding slack variables gives a system $M(s)v=d$ with $v\ge0$ and fixed $d$. Free variables, if retained, can be split into positive and negative parts while keeping each $g$ as a single nonnegative variable. In a feasible system, the columns with positive coefficients in a solution can be chosen linearly independent. Otherwise, move along a linear dependence until a positive coefficient falls to zero and repeat.

For each proposed set of independent columns, choose an equal number of rows that form a nonsingular square minor. Cramer's rule tests nonnegativity by the separate signs of the denominator and numerator minors. Augmenting by $d$ and one remaining row at a time tests consistency on all rows. The empty support works precisely when $d=0$. Each minor uses at most one capacity-dependent column per tier and is affine in that tier's shares with the others held fixed. Taking the union over choices of supports, rows, and weak price orders proves the claim. For two tiers, every comparison has the form
\[
 c+A^\top s^H+B^\top s^F+(s^H)^\top D s^F
 \quad\text{compared with zero},
\]
with coefficients determined by the ranking frequencies. Holding either tier fixed gives a finite union of regions cut out by strict or weak linear inequalities and equalities.
\end{proof}

We next examine the boundary in the single-seat example. Consider the three equally large groups of Section~\ref{sec:threeprices}, with upper rankings $KYZ,KZY,YZK$ and fallback rankings $UVW,VUW,VWU$. The tiers have equal totals. Measure seats in units of one third of a tier, so each conditional row has mass one and columns sum to the displayed capacities. Set
\[
 q^H=(1,\lambda,2-\lambda),\qquad q^F=(5/2-\mu,1/2,\mu),
 \qquad 1/3<\lambda<1/2,\quad 1/4<\mu<1/2.
\]
We show that a fair assignment admits equal-income support exactly when $\lambda(1+4\mu)>1$.

In the fallback tier, $U$ has more seats than group 1 can consume. A $V$ fan must therefore take some $U$, so $p_V>p_U$. Group 1 takes no $V$, and each $V$ fan receives $1/4$ at $V$. Even all $W$ seats leave group 3 short of its remaining $3/4$, so it must buy $U$, requiring $p_W>p_U$. The first two groups then take no $W$. The unique rows and complete price order are
\[
 (1,0,0),\quad(3/4,1/4,0),\quad(3/4-\mu,1/4,\mu),
 \qquad p_V>p_W>p_U.
\]
The rows satisfy the first two rank cutoffs for each group. Writing $L_i$ for their bills gives $\delta=L_2-L_1=(p_V-p_U)/4>0$. At each fixed $\delta>0$, the ratio $(L_3-L_2)/\delta$ ranges over $(0,4\mu)$ as $p_W$ varies between the other two prices.

In the upper tier, equal budgets require $E_1-E_2=\delta>0$. The two $K$ fans receive equal $K$ shares, and group 1's second cutoff gives it weakly more $Y$ than group 2. Hence $p_Y>p_Z$, group 1 receives positive $Y$, group 2 receives none, and $p_K>p_Y$. Group 3 then receives no $K$. Clearing and fairness give precisely the rows
\[
 (1/2,b,1/2-b),\qquad (1/2,0,1/2),\qquad (0,\lambda-b,1-\lambda+b),
 \quad 0<b\le\lambda/2.
\]
The upper bound on $b$ follows from group 3's first-cutoff comparison. Set $g=p_Y-p_Z>0$ and $h=p_K-p_Y>0$. Then $\delta=bg$ and
\[
 \frac{E_2-E_3}{\delta}
 =1+\frac{1/2-\lambda}{b}+\frac{h}{2bg}>\frac{1}{\lambda}-1.
\]
Taking $b=\lambda/2$ and $g=\delta/b$, then varying $h>0$, attains every ratio above this lower bound. Common budgets require the same ratio in both tiers. The intervals intersect precisely when $1/\lambda-1<4\mu$, with equality excluded. PS gives groups 1 and 2 identical upper rows throughout, because $Y$ runs out at time $\lambda<1/2$, before $K$ fills. In the sixty-family example, $\lambda=2/5$, and the two fallback designs have $\mu=3/10$ and $4/10$, on opposite sides of $3/8$.

The boundary arc $\mu=(1/\lambda-1)/4$ cannot be contained in a finite union of straight lines. Any Boolean combination of finitely many affine sign comparisons in the two tiers' shares can change value only on the corresponding lines in this plane. Common scaling realizes every rational point with integer seats. Near an arc point off these lines, rational points on both sides have identical comparison signs. Thus, no fixed finite family of affine comparisons in the joint shares suffices for all integer market sizes with these type proportions.

\subsection{Two local rankings}

For three schools, each pair of local rankings admits a direct capacity test. Two distinct orders either share a first or last school, are reversals, or can be written $A B C$ and $B C A$ after exchanging group labels and renaming schools. A common first or last school forms a shared prefix boundary. The prefix argument of Theorem~\ref{thm:general} fixes the probability on both sides of that boundary. The associated singleton contributes a constant, and the remaining two schools are governed by Theorem~\ref{thm:affine}, with their own total capacity. For a common first choice, raise the singleton price above the two-school block; for a common last choice, raise the block above the singleton. Either translation changes both bills equally. A unanimous tier contributes only a common bill. Reversals use Proposition~\ref{prop:opposite}. The following argument treats the remaining case and permits any number of intervening schools.

Let a fraction $t\in(0,1)$ rank $A,B_1,\ldots,B_r$ and the remainder rank $B_1,\ldots,B_r,A$, where $r\ge2$. Measure all seat shares relative to the tier total, write $a,\kappa_1,\ldots,\kappa_r$ for these shares, and set $s=1-t$. Let $\delta$ denote the first group's tier bill minus the second group's. Its possible signs are as follows:
\[
\begin{array}{c|c}
\text{seat shares}&\text{attainable signs}\\ \hline
 a>t&-\\
 a=t&-,0,+\\
 a<t,\ \kappa_1/s>a/t&+\\
 a<t,\ \kappa_1/s\le a/t&-,0,+
\end{array}
\]
Every magnitude of an attainable strict sign can be obtained by scaling. Thus, for arbitrary collections of three-school tiers with at most two local rankings per tier, the cases above determine the admissible signs of each tier's bill difference directly from seat counts. The cross-tier test is again $\delta\in \mathcal L^\perp$. It determines existence even when the two local rows are not unique.

To prove the sign table, normalize each tier lottery to mass one. If the first group takes any $B_i$ while the second takes $A$, the two schools would require opposing strict prices. Thus, when $a>t$, the first group consumes only $A$, while the other consumes $A$ and the entire $B$ list. Decreasing prices along the latter group's ranking support its strictly higher bill. At $a=t$, the groups' supports separate, and each can be priced up or down independently.

Now suppose that $a<t$ and set $u=a/t$. The first group alone takes $A$ with probability $u$. For the prefix $B_1,\ldots,B_k$, let $\Delta_k$ be its probability for group two minus its probability for group one. The local SD restrictions reduce to $0\le \Delta_k\le u$ for each prefix, with $\Delta_r=u$. Every $B_{k+1}$ has a consumer who ranks $B_k$ above it, so after translation $p_{B_1}>\cdots>p_{B_r}=0$. With $g_k=p_{B_k}-p_{B_{k+1}}>0$, the first group's relative bill, in tier-mass units, is
\[
                  u p_A-\sum_{k=1}^{r-1}g_k \Delta_k.
\]
A positive bill is always possible. Give each group its remaining mass over the $B$ schools in proportion to capacity and set $p_A>p_{B_1}$. The prefix differences increase from zero to $u$. If $\kappa_1/s>u$, giving all of $B_1$ to the second group would violate $\Delta_1\le u$. The first group must therefore consume $B_1$, implying $p_A>p_{B_1}$ at every admissible price. Since $\Delta_k\le u$, its bill difference is at least $u(p_A-\sum_k g_k)=u(p_A-p_{B_1})>0$.

If $\kappa_1/s\le u$, give all of $B_1$ to the second group. Split both groups' remaining masses in proportion to capacity on $B_2,\ldots,B_r$. Then $\Delta_1=\kappa_1/s>0$, and the subsequent $\Delta_k$ interpolate between $\Delta_1$ and $u$, so all SD inequalities hold. Choose $p_A>p_{B_2}$ and a strict ladder on $B_2,\ldots,B_r$. Raising $p_{B_1}$ above every other price changes only the second group's bill, eventually making it strictly higher. Raising $p_A$ then yields equality and either sign. The first group's local school probabilities and these order restrictions remain unchanged throughout.

\section{Attainable tier bills}\label{app:local}

We compute the tier bill differences in the two-tier component test from rankings and capacities. In any number of tiers, the same differences enter Theorem~\ref{thm:general} because reference bills cancel.

In a tier with any number of schools and components, fix a weak price order. A type may consume a school only if every school it prefers costs strictly more. Together with these zero restrictions, \eqref{eq:localcap}--\eqref{eq:localeq} define a bounded rational polytope $P$ of local rows. Enumerate all weak orders, discarding empty polytopes, and list the vertices $V$ of each remaining $P$. Up to a constant, the price vector is $\sum_j g_j\one_{U_j}$, where $U_j$ are the successive proper upper level sets and $g_j>0$ their price increments. With one price level the sum is empty.

Number the components $0,\ldots,k-1$; let $c(r)$ be the label of $r$ and let $r_0$ be any local reference in component 0. For a vertex $v$ (a matrix of local rows), let $M_v$ have entries $(v_r-v_{r_0})(U_j)$. Extend the difference vector by the reference entry $d_0:=0$ and write $e(d)_r=d_{c(r)}$. The attainable differences for this tier satisfy
\[
 e(d)\ \in\ \operatorname{conv}\{M_v g:v\in V\}
       \quad\text{for some }g>0\text{ and some enumerated order}.
\]
For fixed $g$, relative bills are a linear image of $P$, hence the convex hull of the vertex images. Conversely, a convex combination of these images gives fair clearing rows at prices satisfying every revealed comparison. Apply the test to $d$ and $-d$ in the two tiers. Writing each convex combination with nonnegative weights summing to one gives finitely many rational polynomial systems, decidable by real quantifier elimination \citep{BPR}. Binary tiers admit the simpler test in Theorem~\ref{thm:affine}.

Suppose instead that there are exactly two full ranking pairs, which differ on each side. Each tier has one local ranking per component. Its three possible bill signs can then be decided by linear programs, even when both local rankings run over many schools. For each enumerated price order and its polytope $P$, set $a_U(z)=(z_1-z_2)(U)$ for each proper upper level set. A positive bill difference is attainable for that order if and only if $\max_{z\in P}a_U(z)>0$ for some such $U$. A negative difference is attainable if and only if $\min_{z\in P}a_U(z)<0$ for some $U$. A zero difference is attainable if and only if either both strict signs are attainable for this same order, or the linear system $a_U(z)=0$ for all its upper level sets has a solution $z\in P$.

To prove the strict tests, observe that the difference in bills is $\sum_j g_j a_{U_j}(z)$. A selected strictly positive or negative term can dominate the other terms by increasing its price increment. For the zero test, the domain $P\times\{g:g>0\}$ is connected, so opposite attainable signs give a zero between them. If the sum is zero at $(z,g)$ and a coefficient is nonzero, a sufficiently small perturbation of its strictly positive increment yields both signs. If all coefficients vanish, this $z$ satisfies the linear system. With just one price level, the system is vacuous and the only sign is zero. Taking the union of the resulting sign sets over price orders within each tier and applying the two-component sign criterion in Section~\ref{sec:general} completes the test. Combining positive and negative signs from different orders would not by itself prove the attainability of zero within either order.

Opposite bill rankings can fail with three components. There are four families in each of three groups. Denote schools within each tier by $K,Y,Z$; the two tiers have distinct schools. The groups' local rankings, from best to worst, and capacities are
\[
\begin{array}{c|ccc|c}
 &1&2&3&(q_K,q_Y,q_Z)\\ \hline
 H&KYZ&KZY&YZK&(2,1,3)\\
 F&KYZ&YKZ&YZK&(3,2,1).
\end{array}
\]
Only the three displayed pairs occur. Write $E_i$ and $L_i$ for group $i$'s upper and fallback bills, each multiplied by four. Both tiers can realize $E_1>E_2>E_3$ and $L_1<L_2<L_3$ simultaneously at locally admissible prices. Yet no common budget supports a fair assignment.

To see the obstruction, also multiply each local row by four, giving mass two and column totals equal to the displayed capacities. In $F$, the last two groups have the same probability at their shared favorite $Y$. Some $Y$ fan must consume $K$, since group 1 alone can absorb at most two of its three seats. Thus $p_Y>p_K$, group 1 takes no $Y$, and groups 2 and 3 receive one unit of $Y$ each. If $p_Z\ge p_K$, groups 1 and 2 cannot consume $Z$, which they rank below $K$. If $p_Z<p_K$, group 3 cannot consume $K$, which it ranks below $Z$. In either case, clearing gives the three rows $(2,0,0),(1,1,0),(0,1,1)$. They are locally SD-envy-free, and local demand requires $p_Y>\max(p_K,p_Z)$. Consequently,
\[
 L_2-L_1=p_Y-p_K>0,\qquad L_3-L_2=p_Z-p_K<L_2-L_1.
\]

Cancellation would therefore require $E_1>E_2$. In $H$, the first two groups have the same mass at their common favorite $K$, and group 1 weakly prefers its own $K,Y$ cutoff. A strict bill advantage requires group 1 to receive strictly more $Y$ than group 2 and $p_Y>p_Z$. Group 2 cannot consume $Y$, and group 1's consumption of $Y$ implies $p_K>p_Y$. Group 3 cannot consume $K$. Clearing gives rows $(1,\omega,1-\omega),(1,0,1),(0,1-\omega,1+\omega)$ with $0<\omega\le 1/2$. The upper bound follows from group 3's SD comparison with group 1 at its favorite school $Y$, which requires $1-\omega\ge\omega$. Hence
\[
 E_1-E_2=\omega(p_Y-p_Z)>0,\qquad E_2-E_3=(p_K-p_Y)+\omega(p_Y-p_Z)>E_1-E_2.
\]
The second upper-tier gap exceeds the first, while the second fallback gap is smaller. To obtain the claimed opposite rankings, set $\omega=1/4$ and take prices $(3,2,0)$ above and $(0,3,1)$ below. The rows satisfy all local SD and demand comparisons. Rescaling prices can offset either gap separately, but equal budgets require both offsets at once.

\section{A finite-replica rate for random priority}\label{sec:replica}

\citet{CK} establish convergence of random priority to PS under replication. In the balanced market below, the chance of receiving one's less preferred fallback measures the entire distance to the equal-budget allocation.

\begin{corollary}\label{cor:rate}
Take $2k$ families of each type with rankings $h\succ f_1\succ f_2$ and $h\succ f_2\succ f_1$, and capacities $(2k,k,k)$, for $k\ge1$. Random priority gives each family probability $1/2$ on $h$ and probability
\[
 \epsilon_k=\frac{\binom{2k}{k}^2}{8\binom{4k}{2k}}
     \ \sim\ \frac{1}{4\sqrt{2\pi k}}
\]
on its inferior fallback. The total variation distance of each row to the unique SD-envy-free supported assignment is exactly $\epsilon_k$. Every finite random-priority assignment is unsupported.
\end{corollary}
\begin{proof}
Let $H_k$ be the number of families preferring $f_1$ in the last $2k$ positions. If $H_k>k$, exactly $H_k-k$ families who prefer $f_1$ must take $f_2$. If $H_k<k$, the roles reverse. Thus precisely $|H_k-k|$ families miss their favorite fallback in each realization. Symmetry across identities and the two types gives $\epsilon_k=\mathbb E|H_k-k|/(4k)$ and $\Pr(H_k=t)=\binom{2k}{t}^2/\binom{4k}{2k}$.

Put $c_j=\binom{2k}{k+j}$ for $0\le j\le k$ and $c_{k+1}=0$. The recursion $(k+j+1)c_{j+1}=(k-j)c_j$ gives
\[
 4kj c_j^2=(k+j)^2c_j^2-(k+j+1)^2c_{j+1}^2.
\]
Summing over $1\le j\le k$ gives $\sum j c_j^2=k c_0^2/4$. Symmetry yields the formula, and Stirling's approximation gives the equivalent. The supported target moves just the inferior probability to the better fallback, leaving the common-school probability fixed. Theorem~\ref{thm:rp} excludes finite support.
\end{proof}
For $k=1,2,3$, the inferior-fallback shares are $1/12,9/140,25/462$. At every finite $k$ both types receive a positive share of their less preferred fallback, requiring opposite price comparisons.

\bookmarksetup{startatroot}
\renewcommand{\bibsection}{\section*{\refname}\addcontentsline{toc}{section}{\refname}}

\end{document}